\documentclass[%
  aps,
  prx,
  reprint,
  twocolumn,
  superscriptaddress,
  amsmath,
  amssymb,
  longbibliography,
  floatfix,
]{revtex4-2}

\usepackage{graphicx}
\usepackage{bm}
\usepackage{mathtools}
\usepackage{physics}
\usepackage{booktabs}
\usepackage{xcolor}
\usepackage{placeins}
\usepackage[colorlinks=true,linkcolor=blue,citecolor=blue,urlcolor=blue]{hyperref}

\newcommand{\Exp}{\mathbb{E}}
\newcommand{\kket}[1]{|#1\rangle\!\rangle}
\newcommand{\bbra}[1]{\langle\!\langle #1|}
\newcommand{\bbraket}[2]{\langle\!\langle #1 | #2 \rangle\!\rangle}

\begin{document}

\title{Tensor-Network Balanced Truncation for Open Quantum Dynamics}

\author{Huanhai Zhou}
\affiliation{Thrust of Advanced Materials, Function Hub,
The Hong Kong University of Science and Technology (Guangzhou),
Guangzhou 511453, China}

\author{Bo-Rui Jin}
\affiliation{Thrust of Advanced Materials, Function Hub,
The Hong Kong University of Science and Technology (Guangzhou),
Guangzhou 511453, China}

\author{Jin-Guo Liu}
\email{jinguoliu@hkust-gz.edu.cn}
\affiliation{Thrust of Advanced Materials, Function Hub,
The Hong Kong University of Science and Technology (Guangzhou),
Guangzhou 511453, China}
\affiliation{QudeLeap Research, Shanghai 200030, China}

\date{\today}

\begin{abstract}
Long-time simulation of open quantum systems is key to understanding photosynthetic energy transfer, ultrafast spectroscopy, and collective quantum emission.
In realistic environments, strong system-bath coupling challenges perturbation theory, while tracking non-Markovian memory across thousands of active bath modes makes direct simulation prohibitively expensive.
Tensor networks are state-of-the-art non-perturbative tools at these scales, yet rapid bond-dimension growth limits simulation times and system sizes.
In this work, we identify the standard truncation rule as a key bottleneck in tensor-network simulations.
Truncating by instantaneous weight alone can discard small memory components that feed back later and strongly alter future observables.
We therefore develop \emph{tensor-network balanced truncation} (TNBT), which retains states by their future impact on system observables.
Our TNBT solvers cut computational cost by up to $10^4\times$ relative to a standard path-integral solver and extend converged simulations of phonon-coupled superradiance to $40$ quantum dots.
TNBT also achieves the first non-perturbative simulation of room-temperature two-dimensional electronic spectroscopy for the full $27$-site light-harvesting complex~2 with explicit quantum baths.
Without fitting model parameters to the measured spectra, TNBT reproduces experiment with correlations of $0.93$--$0.97$.
The same truncation rule enables both time-local and path-integral solvers to reach experimental scales.
\end{abstract}

\maketitle

\section{Introduction}
\label{sec:intro}

Long-time simulation of open quantum systems links microscopic models to experiment across chemistry, quantum optics, and quantum information~\cite{adolphs_2006_proteins,ishizaki_2009_theoretical,lorenzoni_2025_full,ren_2018_tdmrg,schroder_2019_tensor,thoenniss_2023_efficient,kim_2018_superradiant,cosacchi_2021_accuracy,white_2020_demonstration}.
Yet reaching experimental time and length scales remains a central challenge~\cite{breuer_2002_theory,devega_2017_dynamics,lacroix_2026_tensor}.
At room temperature, microscopic models can include thousands of vibrational modes.
Strong system-bath coupling challenges perturbation theory, while non-Markovian memory requires simulations to retain correlations that influence the system at later times~\cite{ishizaki_2009_theoretical,cupellini_2020_absorption,cosacchi_2021_accuracy,wiercinski_2024_polaron}.
Meanwhile, direct exact integration in a full product basis scales exponentially with the number of active bath modes.

\begin{figure*}[t]
  \centering
  \includegraphics[width=\textwidth]{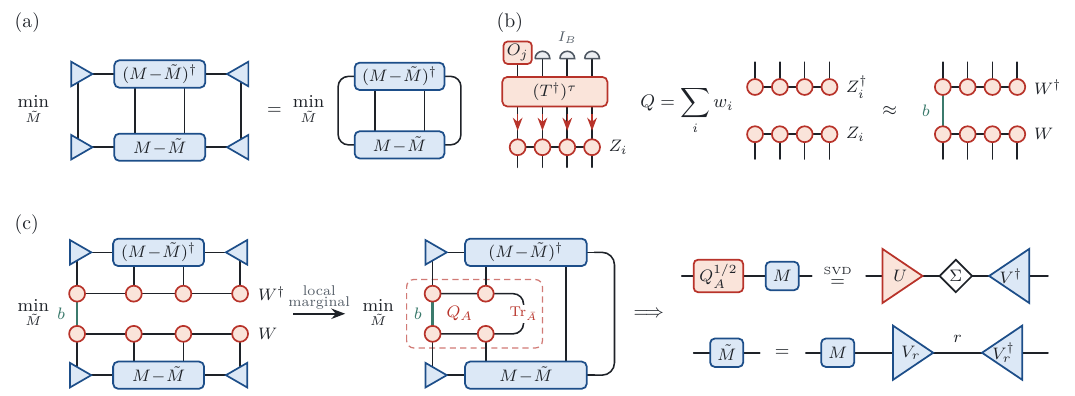}
  \caption{Tensor-network balanced truncation (TNBT) across a generic bond cut $A|B$ (for combs, trees, and process tensors). (a)~Unweighted truncation ($Q = I$): contracting outer canonical isometries (triangles) collapses the environment to identity arcs, reducing global 2-norm minimization to local singular value decomposition (SVD) of $M$. (b)~Observability metric: evolving system probes $O_j$ tensored with bath identity $I_B$ backward under $(T^\dagger)^\tau$ yields snapshots $Z_i$ for probe-lag pairs $i = (j,\tau)$ with weights $w_i$, compressed along sample leg $b$ into $W$ ($W^\dagger W \approx Q$). (c)~Weighted truncation: tracing out the side-$B$ complement $\bar{A}$ of $W^\dagger W$ gives $Q_A = \operatorname{Tr}_{\bar{A}}(W^\dagger W) = Q_A^{1/2\dagger}Q_A^{1/2}$ and reduces truncation to one rank-$r$ weighted SVD ($Q_A^{1/2}M = U\Sigma V^\dagger$, $\widetilde{M} = M V_r V_r^\dagger$, acting on $M_\perp$ under trace pinning).}
  \label{fig:tnbt}
\end{figure*}

Two decades of methodological work have targeted this exponential barrier.
Hierarchical equations of motion (HEOM)~\cite{ishizaki_2009_theoretical,strumpfer_2009_light} and iterative path integrals~\cite{kundu_2022_b} provide exact benchmarks for small systems with smooth baths.
However, their memory cost grows rapidly for structured vibrational spectra or large Hilbert spaces.
Tensor networks (TNs) have become the leading non-perturbative tool at these scales by compressing system-bath correlations into low-rank factors~\cite{schollwock_2011_density,orus_2019_tensor,lacroix_2026_tensor}.
Existing open-system TNs follow three main routes.
Wavefunction TNs evolve pure system-bath states or trajectories on chain, star, or tree networks~\cite{prior_2010_efficient,chin_2010_exact,daley_2014_quantum,borrelli_2017_simulation,ren_2018_tdmrg,tamascelli_2019_efficient,schroder_2019_tensor}.
Time-local operator TNs compress mixed states, dissipation-assisted matrix product factorizations (DAMPF), or HEOM hierarchies~\cite{verstraete_2004_mpdo,zwolak_2004_mixed,werner_2016_positive,kshetrimayum_2017_simple,tamascelli_2018_nonperturbative,shi_2018_efficient,borrelli_2019_density,somoza_2019_dissipation,ke_2023_tree,lorenzoni_2025_full}.
Time-nonlocal path-integral TNs compress bath influence functionals along the time axis, spanning time-evolving matrix product operators (TEMPO)~\cite{strathearn_2018_efficient}, process-tensor and influence-functional representations~\cite{jorgensen_2019_exploiting,fux_2023_chains,thoenniss_2023_efficient,cygorek_2022_simulation,cygorek_2024_sublinear,link_2024_open}, and comb causal TEMPO (CCTEMPO)~\cite{richter_2026_comb}.

Despite these advances, rapid bond-dimension growth still blocks simulations when many-body entanglement, multi-site structured baths, and long times coincide.
Important open problems remain unresolved, and key experiments lack a full microscopic explanation.
In waveguide quantum optics, semiconductor quantum dots show cooperative superradiance~\cite{kim_2018_superradiant} reshaped by non-Markovian acoustic phonons~\cite{krummheuer_2005_pure,wiercinski_2024_polaron}.
Previous simulations revealed a plateau in the normalized peak intensity for arrays of up to $20$ emitters~\cite{richter_2026_comb}.
Whether this plateau persists in larger arrays has therefore remained open.

A similar barrier confronts ultrafast spectroscopy of photosynthetic complexes.
Room-temperature two-dimensional electronic spectroscopy (2DES) of the $27$-site bacterial light-harvesting complex~2 (LH2), composed of an $18$-pigment B850 ring and a $9$-pigment B800 ring~\cite{papiz_2003_structure}, tracks exciton delocalization, depolarization, and inter-ring energy transfer~\cite{keil_2026_ultrafast}.
Cooling sharpens the spectral lines but also changes how excitons move.
Keil \emph{et al.} found that shallow traps hinder exciton motion at cryogenic temperatures yet have little effect at room temperature~\cite{keil_2026_ultrafast}.
The decay of polarization anisotropy probes exciton motion within the B850 ring.
The growth of a cross-peak tracks energy transfer from the B800 ring to the B850 ring~\cite{keil_2026_ultrafast}.
Together, these signals test whether a single microscopic model can predict both processes.
Prior LH2 studies addressed optical lineshapes~\cite{novoderezhkin_2006_dynamics,cupellini_2020_absorption}, single-exciton relaxation~\cite{strumpfer_2009_light,kundu_2022_b}, and 2DES using excitonic and coarse-grained models~\cite{Rancova_2014,Zhong_2024}.
Non-perturbative simulation across all $351$ two-exciton states and thousands of vibrational modes requires tracking system-bath correlations across all three spectroscopic intervals (excitation, waiting, and detection).
A non-perturbative microscopic explanation of the measured room-temperature 2D spectra and polarization dynamics has therefore remained an open problem.

These limits share a common bottleneck in the truncation rule.
Solvers in all three TN classes inherit unweighted local SVD from closed-system dynamics [Fig.~\ref{fig:tnbt}(a)].
In closed systems, unitary evolution preserves the 2-norm, so minimizing the instantaneous full-state error remains optimal under subsequent exact evolution.
Dissipation and bath tracing break this guarantee for the reduced state.
Standard SVD spends bond dimension on large bath modes that decay or never feed back into the system.
At the same time, it can discard small memory components that drive later system dynamics.
Even when path-integral solvers compress bare-bath influence functionals along time, their truncation remains blind to future coupled system dynamics and target observables, and multi-site propagation still relies on unweighted local SVD.
Many previous studies designed increasingly complex network topologies while leaving this closed-system truncation rule intact.
Related work has explored truncation that preserves local observables~\cite{White_2018}, balanced truncation for compressing local matrix product operators (MPOs)~\cite{parker_2020_local}, and temporal matrix-product compression bounded by local operator entanglement in closed dynamics~\cite{Carignano_2024}.
Changing the truncation criterion itself allows even simple networks to reach long times with small bond dimensions.

Here we introduce \emph{tensor-network balanced truncation} (TNBT), inspired by balanced truncation in control theory~\cite{moore_1981_principal,gugercin_2004_survey,antoulas_2005_approximation}.
Instead of minimizing instantaneous norm error, TNBT weights each bond cut by its future impact on system observables.
We obtain this observability weight by evolving system operators backward under the adjoint dynamics with the same solver [Fig.~\ref{fig:tnbt}(b)].
Minimizing this weighted error across a cut is in general a variational problem.
In practice, tracing out one side of the weight reduces it to a single local weighted SVD [Fig.~\ref{fig:tnbt}(c)].
Because TNBT modifies only the truncation metric without changing network topology, it applies across density-matrix, hierarchical, and path-integral tensor networks.
Here we focus on these linear representations, where system observables are linear functionals and the observability metric is exact and state-independent.
In principle, the same metric extends to wavefunction networks, the time-dependent variational principle, and stochastic reconfiguration (Appendix~\ref{app:extensions}).

We test TNBT in both a simple time-local operator comb (an electronic matrix-product backbone with oscillator bath chains as arms) and path-integral CCTEMPO.
With the solver and time step fixed, replacing SVD with TNBT cuts computational cost by $21\times$ on the $7$-site Fenna--Matthews--Olson (FMO) complex at a $1\%$ error tolerance.
Combined with a single-excitation process-tensor solver and a larger time step, TNBT lowers total cost by $10^4\times$ relative to C++ CCTEMPO at a $1.6\%$ tolerance (Fig.~\ref{fig:fmo}).
For waveguide quantum dots, the TNBT comb cuts cost by $370\times$ relative to C++ CCTEMPO at $12$ emitters and extends converged simulations to $40$ phonon-coupled emitters, confirming that the non-Markovian superradiance plateau persists at radiative lifetimes of $50$ and $500\ \mathrm{ps}$ (Fig.~\ref{fig:qd_pareto}).
Finally, TNBT enables the first non-perturbative simulation of room-temperature 2DES for the full $27$-site LH2 complex with explicit quantum baths throughout all three intervals.
We use the published microscopic Hamiltonian~\cite{cupellini_2020_absorption} without fitting model parameters to the 2DES data.
It reproduces measured 2D spectra with full-map Pearson correlations of $0.93$--$0.97$ and captures the polarization dynamics~\cite{keil_2026_ultrafast} while isolating inaccuracies in the microscopic model (Figs.~\ref{fig:lh2_2des} and~\ref{fig:lh2_dynamics}).
Section~\ref{sec:method} formulates TNBT and its comb implementation, and Sec.~\ref{sec:results} presents the FMO, quantum-dot, and LH2 studies.

\section{Methodology}
\label{sec:method}

\subsection{Tensor-Network Balanced Truncation}
\label{sec:universal_bt}

We formulate tensor-network balanced truncation (TNBT) for a composite system-plus-bath density operator $\rho(t)$ evolving under a linear propagator $T$:
\begin{equation}
  \rho(t_{k+1}) = T\rho(t_k), \qquad \rho_S(t_k) = \operatorname{Tr}_B \rho(t_k).
  \label{eq:linear_eom}
\end{equation}
Here $\rho_S(t_k)$ is the reduced density matrix of a $d_S$-level system, and $\operatorname{Tr}_B$ traces out the bath.
For clarity we write the equations for a density operator, but the same derivation applies to any linear open-system tensor-network representation with linear readout of $\rho_S$, including hierarchical equations of motion (HEOM) and path-integral solvers.
We first take $T$ to be time-independent; for time-dependent propagators or optical pulses, the adjoint operations simply act in reverse order.

Suppose a bond truncation at step $k$ introduces a state error $\delta\rho$.
After $\tau$ subsequent steps, this error shifts the reduced system state by $\delta\rho_S(t_{k+\tau}) = \operatorname{Tr}_B[T^\tau \delta\rho]$.
Choosing a finite set of future lags $\mathcal{T}$ and nonnegative weights $w_\tau$ (including $\tau = 0$ when scoring the instantaneous readout), the cumulative squared Frobenius error on the reduced system is
\begin{equation}
  \mathcal{E}(\delta\rho) = \sum_{\tau\in\mathcal{T}} w_\tau \|\delta\rho_S(t_{k+\tau})\|_F^2,
  \label{eq:future_error}
\end{equation}
where $\kket{A}$ denotes operator vectorization under the Hilbert--Schmidt inner product $\bbraket{A}{B} = \operatorname{Tr}(A^\dagger B)$ and $\|A\|_F^2 = \bbraket{A}{A}$.
For closed unitary evolution ($T\rho = U\rho U^\dagger$ with unitary $U$ and no bath trace), $\|\delta\rho(t_{k+\tau})\|_F = \|\delta\rho\|_F$ for every $\tau$, so Eq.~\eqref{eq:future_error} reduces up to a positive scale factor to unweighted local SVD.
Under dissipation or bath tracing, however, future system error no longer matches the instantaneous state norm.

To express Eq.~\eqref{eq:future_error} as a quadratic form in $\delta\rho$, we expand the system norm over probe operators.
When only a small set of physical observables $\{O_j\}$ is needed (such as collective emission intensity or optical transition dipoles), we target $\sum_j \kket{O_j}\bbra{O_j}$ directly, requiring only $O(1)$ probes independent of system size.
When the full reduced density matrix $\rho_S(t)$ or a large family of observables is targeted, we use either a complete orthonormal operator basis (for moderate $d_S$) or a stochastic trace estimator with isotropic random probes $O$ satisfying
\begin{equation}
  \Exp_O\!\left[\kket{O}\bbra{O}\right] = \mathcal{I}_S,
  \label{eq:2design}
\end{equation}
where $\mathcal{I}_S$ is the identity superoperator on the system.
When trace is conserved separately ($\bbraket{I_S}{\delta\rho_S} = 0$), we remove the non-decaying identity mode $I_S$ and draw $O$ from the traceless Hermitian subspace ($\Exp_O[\kket{O}\bbra{O}] = \mathcal{I}_S - \tfrac{1}{d_S}\kket{I_S}\bbra{I_S}$), realized for example by Gaussian traceless Hermitian matrices or state 2-designs.
In this stochastic setting, random probing acts as randomized range finding: the required sample count scales with the effective observability rank across the cut rather than the full operator dimension $d_S^2$ (and only logarithmically with system size when targeting fixed-weight local observables with local probes).
Accordingly, the resulting metric protects the targeted observables and dominant observable subspace, rather than arbitrary high-weight nonlocal correlations whose observability spectrum does not decay.

Inserting Eq.~\eqref{eq:2design} into $\|\delta\rho_S(t_{k+\tau})\|_F^2$ and moving the evolution to the Heisenberg picture gives
\begin{align}
  \|\delta\rho_S(t_{k+\tau})\|_F^2
  &= \Exp_O\!\left[\left|\bbraket{O}{\delta\rho_S(t_{k+\tau})}\right|^2\right] \nonumber \\
  &= \Exp_O\!\left[\left|\bbraket{Z_\tau(O)}{\delta\rho}\right|^2\right],
  \label{eq:heisenberg}
\end{align}
where
\begin{equation}
  \kket{Z_\tau(O)} = (T^\dagger)^\tau \kket{O \otimes I_B}
  \label{eq:backprop}
\end{equation}
evolves each system probe $O$, tensored with the bath identity $I_B$, backward under the adjoint propagator $T^\dagger$.
Summing Eq.~\eqref{eq:heisenberg} over $\mathcal{T}$ yields the future-error metric
\begin{equation}
  \begin{aligned}
    \mathcal{E}(\delta\rho) &= \bbra{\delta\rho}\,Q\,\kket{\delta\rho},\\
    Q &= \sum_{\tau\in\mathcal{T}} w_\tau \Exp_O\!\left[\kket{Z_\tau(O)}\bbra{Z_\tau(O)}\right],
  \end{aligned}
  \label{eq:gramian}
\end{equation}
where $Q \succeq 0$ is the observability Gramian~\cite{moore_1981_principal,antoulas_2005_approximation}.
Summing over multiple lags $\tau \in \mathcal{T}$ scores accuracy across the entire trajectory.
Even when only a single final-time observable is of interest, summing over multiple lags prevents low-rank backward errors from collapsing a single long-time snapshot toward the identity or slowest mode, preserving the full dynamically relevant observable subspace (Appendix~\ref{app:cumulative}).

\paragraph{Metric-weighted bond truncation.}
Consider a generic bipartition cut $A|B$ of a tensor network with local center matrix $M$ [Fig.~\ref{fig:tnbt}(a)].
Unlike classical balanced truncation, which projects the entire global state space onto a low-dimensional flat subspace, TNBT leaves the physical legs and network topology untouched and compresses only virtual bonds.
In principle, replacing $M$ by a rank-$r$ matrix $\widetilde{M}$ under the global metric $Q$ requires solving the variational problem
\begin{equation}
  \min_{\operatorname{rank}(\widetilde{M}) \le r} \bbra{M - \widetilde{M}}\,Q\,\kket{M - \widetilde{M}}.
  \label{eq:variational_cut}
\end{equation}
Indexing the sampled probe-lag snapshots as $Z_i \equiv Z_\tau(O_j)$ with composite weights $w_i$ for $i = (j,\tau)$ and compressing $\{\sqrt{w_i}\,Z_i\}$ along an auxiliary sample leg $b$ yields a single-layer factor $W$ with $W^\dagger W \approx Q$ [Fig.~\ref{fig:tnbt}(b)], so Eq.~\eqref{eq:variational_cut} couples both sides of the cut through a four-layer quadratic objective [Fig.~\ref{fig:tnbt}(c), left].

In practice, to avoid iterative variational solves at every bond sweep, we trace out the side-$B$ complement $\bar{A}$ of $W^\dagger W$ to obtain a one-sided local metric $Q_A = \operatorname{Tr}_{\bar{A}}(W^\dagger W) = Q_A^{1/2\dagger}Q_A^{1/2}$ on side $A$ ($\operatorname{Tr}_{\bar{A}}$ is distinct from the bath trace $\operatorname{Tr}_B$) [Fig.~\ref{fig:tnbt}(c), middle].
This local approximation restores the identity environment on side $B$ and reduces truncation to a single, inversion-free weighted SVD [Fig.~\ref{fig:tnbt}(c), right].
For trace-preserving dynamics, the identity $I_S \otimes I_B$ is an exact stationary left eigenoperator ($T^\dagger I = I$) and carries non-decaying observability weight over long horizons.
Taking this diverging-weight limit in the TNBT objective uniquely isolates and retains the physical trace covector losslessly on each cut (connecting to density-matrix truncation~\cite{White_2018}), leaving the weighted SVD to act strictly on the traceless residual $M_\perp$:
\begin{equation}
  Q_A^{1/2} M_\perp = U\Sigma V^\dagger, \qquad
  \widetilde{M}_\perp = M_\perp V_r V_r^\dagger,
  \label{eq:weighted_svd}
\end{equation}
where $V_r$ holds the leading $r$ right singular vectors.
With singular values $\Sigma = \operatorname{diag}(\sigma_1, \sigma_2, \dots)$, Eq.~\eqref{eq:weighted_svd} attains the exact minimum $\sum_{j>r}\sigma_j^2$ of the local objective $\|Q_A^{1/2}(M_\perp - \widetilde{M}_\perp)\|_F^2$ at the same asymptotic cost as standard SVD, while avoiding matrix inversion of $Q_A$ (which is generically rank-deficient).
Details of trace pinning in excitation-number sectors, trace-preserving Krylov updates, and randomized factor extraction for $Q_A^{1/2}$ are given in Appendix~\ref{app:details}.

\subsection{Practical Instantiation and Solvers}
\label{sec:instantiation}

\paragraph{Constructing the observability guide.}
In practice, exact backward evolution is as expensive as exact forward evolution.
However, because TNBT needs $Q$ only to rank bond directions rather than to evaluate final observables directly, a modest-rank backward pass with the same solver already captures the dominant observable subspace.
Specifically, we evolve the chosen system probes backward under $T^\dagger$ at low bond dimension, compress the collected snapshots $\{Z_i\}$ into the factor $W$ (with the global identity projected out in trace-preserving solvers), and contract the complement on each cut to form $Q_A^{1/2}$ [Fig.~\ref{fig:tnbt}(b),(c)].
When a single unweighted backward pass is coarse, alternating forward and backward passes refine the guide by using each pass to weight truncation in the opposite direction.
All computational costs reported in Sec.~\ref{sec:results} include this offline guide construction alongside the guided forward propagation.

\paragraph{Solver architectures.}
Because TNBT modifies only the local truncation step [Eq.~\eqref{eq:weighted_svd}], the same rule drops directly into different open-system tensor networks without altering their topology.
We test it on two contrasting architectures in Sec.~\ref{sec:results}:
(i)~a simple time-local \emph{operator comb}, which stores the electronic density operator on a backbone matrix product state (MPS) and attaches independent damped harmonic-oscillator bath chains as comb arms, evolved by symmetric Strang splitting; and
(ii)~the path-integral \emph{comb causal TEMPO} (CCTEMPO) solver~\cite{richter_2026_comb}, where TNBT replaces unweighted SVD during coupled state compression using an offline adjoint guide.
For the operator comb, local oscillator modes can be represented in thermal-Bargmann, Wigner--Hermite, or Hermitian Fock bases (Appendix~\ref{app:details}).
While unweighted SVD depends strongly on the local basis norm, TNBT reweights each cut by future physical observability regardless of that choice.

% Placed here (read on Page 3) so twocolumn figure* lands at top of Page 4 above Sec. III.A.
\begin{figure*}[t]
    \centering
    \includegraphics[width=\textwidth]{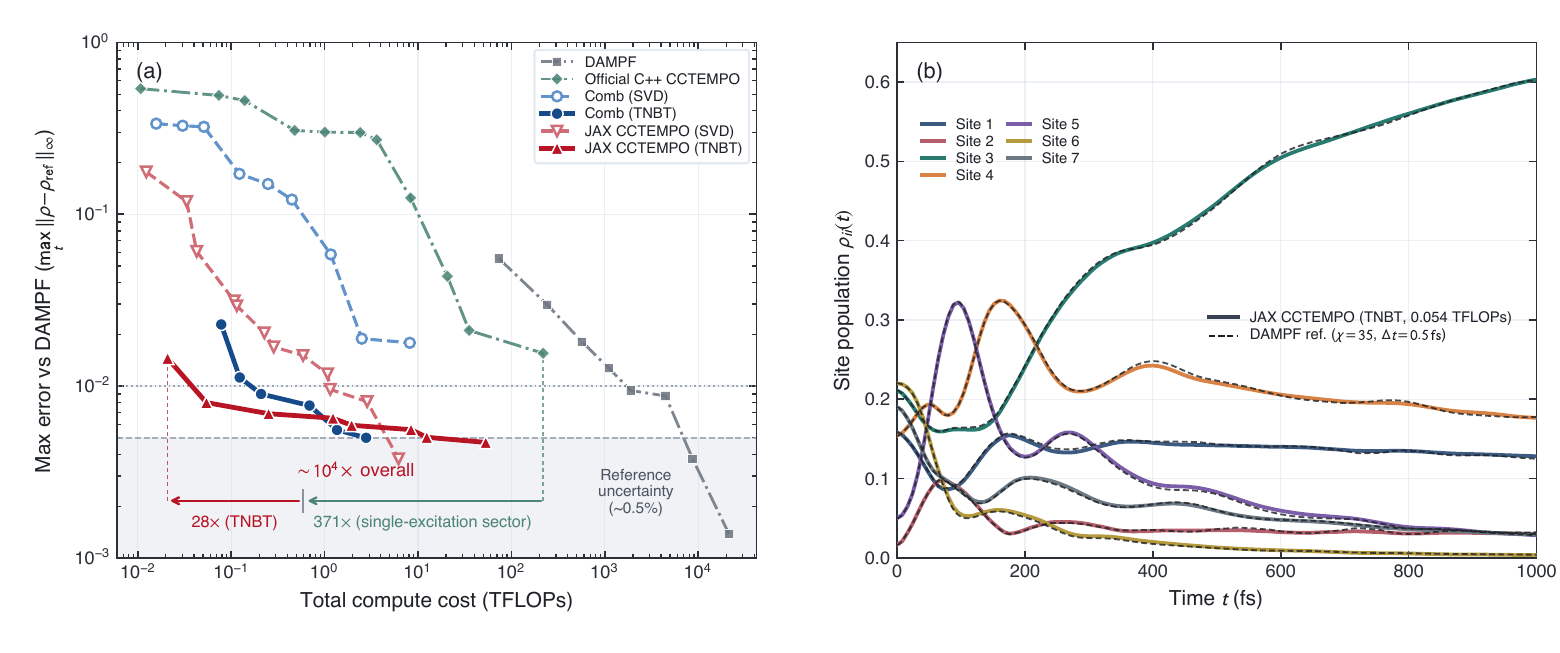}
    \caption{Seven-site FMO at $77\ \mathrm{K}$ after laser excitation. (a)~Maximum entrywise error $\max_t\|\rho(t)-\rho_{\mathrm{ref}}(t)\|_\infty$ ($\|A\|_\infty \equiv \max_{i,j}|A_{ij}|$) against DAMPF (bond dimension $\chi=35$, time step $\Delta t=0.5\ \mathrm{fs}$) versus total work in $\mathrm{TFLOPs}$ ($10^{12}$ floating-point operations), including guide construction. Below a $1.6\%$ ceiling, the arrows compare C++ CCTEMPO ($\Delta t=1\ \mathrm{fs}$) to single-excitation JAX CCTEMPO with SVD ($\Delta t=4\ \mathrm{fs}$, rank $r=10$; $371\times$) and to TNBT ($\Delta t=8\ \mathrm{fs}$, $r=4$; $28\times$, $\sim10^4\times$ overall). Shading marks the $\sim0.5\%$ reference uncertainty. (b)~Site populations $\rho_{ii}(t)$ for JAX CCTEMPO with TNBT ($\Delta t=8\ \mathrm{fs}$, $r=6$) versus DAMPF over $1\ \mathrm{ps}$.}
    \label{fig:fmo}
\end{figure*}

\paragraph{Multidimensional spectroscopy.}
For third-order two-dimensional electronic spectroscopy (2DES), the correlated system-bath density operator evolves across excitation ($t_1$), waiting ($T_2$), and detection ($t_3$) intervals connected by dipole pulse operators.
We apply the dipole pulse maps directly to the correlated tensor network at each interval interface and construct an observability guide for each interval and electronic coherence or population sector (using exact free-bath maps on the ground-state waiting pathway where no tensor cut is needed).
Propagating the final dipole detector backward supplies the detection-interval guide and contracts directly with the forward prefix, while intermediate passes guide the preceding intervals.
The orientationally averaged, pulse-convolved 2DES spectrum is assembled from the guided trajectories and verified independently by convergence across bond dimensions, local cutoff, and time step (Sec.~\ref{sec:lh2}).

\section{Results}
\label{sec:results}

\subsection{Fenna--Matthews--Olson Complex}
\label{sec:fmo}

We benchmark TNBT on the seven-site Fenna--Matthews--Olson (FMO) complex~\cite{ishizaki_2009_theoretical,adolphs_2006_proteins,lorenzoni_2025_full}.
This photosynthetic pigment--protein complex channels excitons from the antenna to the reaction center with near-unit efficiency.
Electronic couplings, reorganization energies, and sharp vibrational peaks share comparable energy scales.
The resulting dynamics exhibit strong non-Markovian memory and long-lived coherence beyond perturbative theories, making FMO a standard testbed for exact open-system solvers.
In the single-excitation manifold, seven coupled sites evolve under $H_S = \sum_{i,j=1}^7 H_{ij}\ket{i}\bra{j}$, with each site coupled to $31$ damped harmonic oscillators ($217$ modes in total) at $T = 77\ \mathrm{K}$~\cite{somoza_2019_dissipation,lorenzoni_2025_full}:
\begin{equation}
  \frac{d\rho_{\mathrm{tot}}}{dt}
  = -i\bigl[H_S + H_{\mathrm{int}},\, \rho_{\mathrm{tot}}\bigr]
  + \sum_{s=1}^{7}\sum_{m=1}^{31} \mathcal{L}_{s,m}\rho_{\mathrm{tot}},
  \label{eq:fmo_me}
\end{equation}
where $\hbar = 1$, $H_{\mathrm{int}} = \sum_{s,m} g_m \ket{s}\bra{s}(b_{s,m} + b_{s,m}^\dagger)$ couples site $s$ with strength $g_m$ to bosonic ladder operators $b_{s,m}$ and $b_{s,m}^\dagger$, and $\mathcal{L}_{s,m}$ is a thermal Lindblad dissipator (Appendix~\ref{app:details}).
Starting from a laser-excited superposition, we evolve the reduced electronic state $\rho(t) \equiv \rho_S(t)$ for $1\ \mathrm{ps}$.
We score the worst-case entrywise error $\max_t \|\rho(t) - \rho_{\mathrm{ref}}(t)\|_\infty$, where $\|A\|_\infty \equiv \max_{i,j}|A_{ij}|$, against the published DAMPF reference (bond dimension $\chi = 35$, time step $\Delta t = 0.5\ \mathrm{fs}$)~\cite{lorenzoni_2025_full}.
Full model parameters and solver details appear in Appendix~\ref{app:fmo}.

Figure~\ref{fig:fmo}(a) compares four solver families in total work ($\mathrm{TFLOPs}$, $10^{12}$ floating-point operations): DAMPF~\cite{somoza_2019_dissipation}, official C++ CCTEMPO from the Automated Compression of Environments (ACE) package~\cite{cygorek_2022_simulation,cygorek_2024_sublinear,richter_2026_comb}, our thermal-Bargmann operator comb (polynomial degree cutoff $D = 6$, Appendix~\ref{app:details}), and our JAX implementation of single-excitation CCTEMPO~\cite{richter_2026_comb}.
Each curve is a Pareto frontier over time step $\Delta t$ and compression budget, counting both offline guides and online evolution.
DAMPF, the comb, and our JAX CCTEMPO truncate by fixed bond dimension ($\chi$ or $r$), whereas official C++ CCTEMPO truncates by singular-value threshold $\varepsilon$.
Like DAMPF, the time-local operator comb reads out $\rho(t)$ at every intermediate time step in a single forward pass.

Standard canonical SVD minimizes the 2-norm error in each solver's native inner product: thermal-weighted $L^2$ for the Bargmann comb and Hilbert--Schmidt for CCTEMPO.

\begin{figure*}[t]
    \centering
    \includegraphics[width=\textwidth]{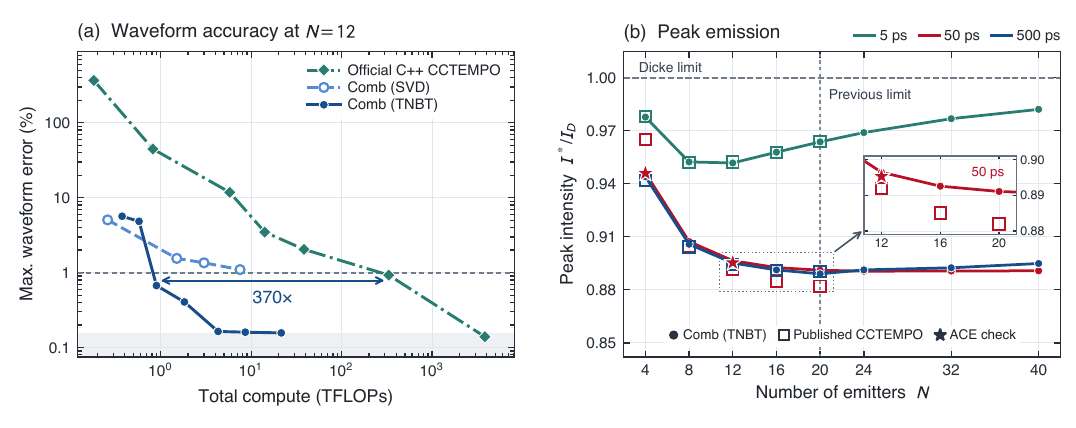}
    \caption{Quantum-dot superradiance at $4\ \mathrm{K}$. (a)~Maximum intensity error for $N=12$ and $1/\gamma=50\ \mathrm{ps}$, in units of the phonon-free Dicke peak $I_D$. We score 56 consecutive $0.5\ \mathrm{ps}$ bins through $28\ \mathrm{ps}$ and count the full $44.5\ \mathrm{ps}$ runs. The arrow compares the cheapest runs below $1\%$ (horizontal line). Shading marks the $0.157\%$ discrepancy between the C++ reference and the high-rank comb (Appendix~\ref{app:qd}). (b)~Peak emission $I^*/I_D$ for $4$ to $40$ dots. Colors distinguish the radiative lifetimes $1/\gamma$. Circles show the TNBT comb and squares show published CCTEMPO results~\cite{richter_2026_comb}. Stars mark independent C++ ACE checks at $\varepsilon=10^{-8}$ for $N=4$ and $12$ at $1/\gamma=50\ \mathrm{ps}$. The inset enlarges this series near the previous limit of $20$ dots.}
    \label{fig:qd_pareto}
\end{figure*}

The single-excitation representation lets us specialize the electronic contractions, while TNBT reduces the bond dimension needed for a given accuracy [Fig.~\ref{fig:fmo}(a)].
At a common $1.6\%$ error ceiling, the official C++ solver costs $218.6\ \mathrm{TFLOPs}$ and our single-excitation solver with TNBT costs $0.0209\ \mathrm{TFLOPs}$.
This overall reduction of about $10^4$ also includes increasing the step from $1$ to $8\ \mathrm{fs}$ (Table~\ref{tab:fmo_bench}).

To isolate the effect of TNBT, we fix the single-excitation solver and the step at $8\ \mathrm{fs}$.
At $1\%$ error, SVD requires $r=16$ and TNBT requires $r=6$ on the sampled grid.
The corresponding costs are $1.15$ and $0.054\ \mathrm{TFLOPs}$, a factor of $21.2$ including the guide.
The Bargmann comb with TNBT reaches the same target at $0.21\ \mathrm{TFLOPs}$, whereas the sampled SVD runs remain above it.
Across $217$ structured bath modes, standard SVD spends rank on decaying or weakly observable combinations, whereas TNBT keeps only the collective modes that drive future electronic states.
Below $\approx 5 \times 10^{-3}$ (shaded band), independent high-rank checks show that the DAMPF reference carries a $\approx 0.5\%$ truncation uncertainty (Appendix~\ref{app:fmo}), so converged curves flatten there.
Across the full $1\ \mathrm{ps}$ window, CCTEMPO (TNBT) matches the DAMPF reference on all seven site populations [Fig.~\ref{fig:fmo}(b)].

\subsection{Quantum-Dot Superradiance}
\label{sec:qd}

Semiconductor quantum dots (QDs) coupled in phase to a one-dimensional waveguide are a leading solid-state platform for cooperative superradiance~\cite{kim_2018_superradiant,richter_2026_comb}.
With local Markovian dephasing, collective radiative decay dominates at large emitter number $N$, driving the normalized peak emission intensity toward the ideal Dicke limit.
Solid-state QDs instead couple to super-Ohmic acoustic-phonon baths~\cite{krummheuer_2005_pure,wiercinski_2024_polaron}.
This non-Markovian environment induces a rapid coherence drop within a $\sim 3\ \mathrm{ps}$ memory time followed by a nonzero plateau, leaving the large-$N$ scaling beyond perturbative extrapolation.
Simulating this regime directly is demanding because collective decay from all $N$ emitters excited explores the full $2^N$-dimensional Hilbert space through highly mixed, globally entangled states coupled to $N$ independent phonon baths.

\begin{figure*}[t]
    \centering
    \includegraphics[width=\textwidth]{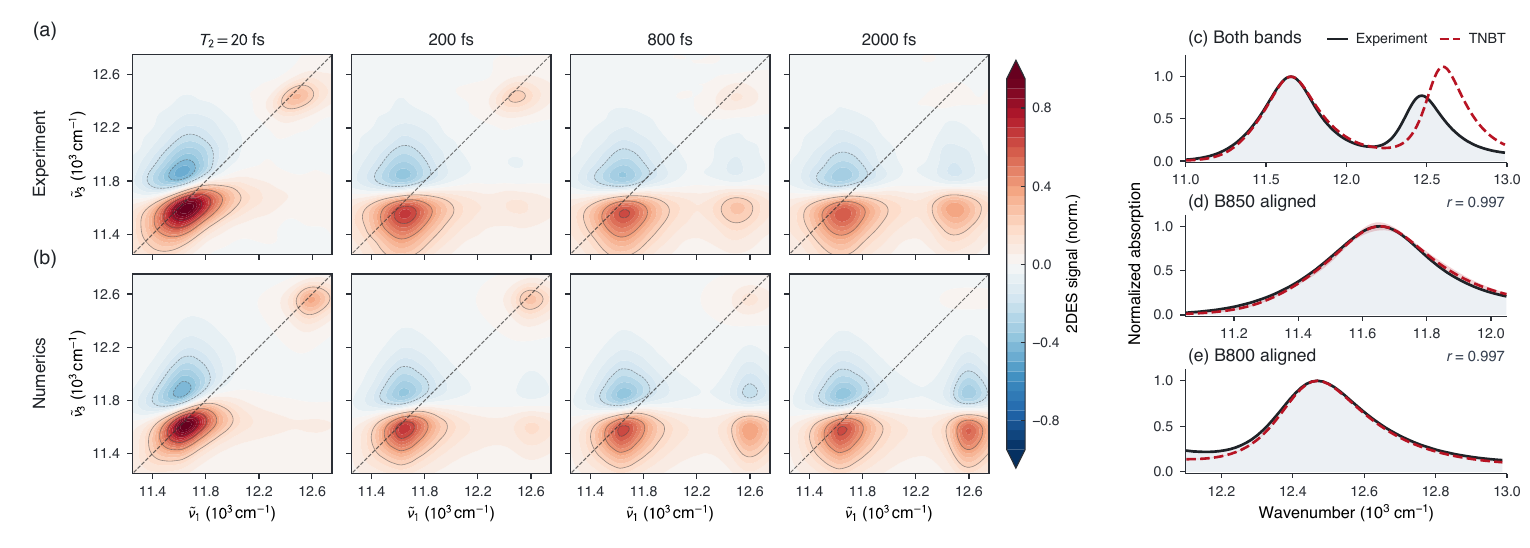}
    \caption{Room-temperature ($293\ \mathrm{K}$) spectroscopy of 27-site LH2 across excitation and detection wavenumbers $\tilde{\nu}_1$ and $\tilde{\nu}_3$. (a)~Measured magic-angle ($54.7^\circ$) absorptive 2DES maps~\cite{keil_2026_ultrafast}. (b)~TNBT simulations for the published microscopic model~\cite{cupellini_2020_absorption} over 48 disorder configurations (108 orientation trajectories). Red and blue contours show positive and negative features, respectively. (c)~Full linear absorption after baseline subtraction, aligned and scaled at B850 (B800/B850 peak ratio $1.12$ for TNBT vs.\ $0.78$ in experiment). (d,e)~Independently aligned and normalized band lineshapes ($r = 0.997$ denotes Pearson correlation). Shading shows twice the standard error of the mean over four 12-configuration blocks.}
    \label{fig:lh2_2des}
\end{figure*}

The joint state obeys
\begin{equation}
  \frac{d\rho}{dt}
  = -i[H_{\mathrm{int}}, \rho]
  + \gamma\,\mathcal{D}[L]\rho
  + \sum_{s,m} \mathcal{L}_{s,m}\rho,
  \label{eq:qd_me}
\end{equation}
where $\hbar = 1$, $H_{\mathrm{int}} = \sum_{s=1}^N \sigma_s^+\sigma_s^- \sum_m g_m (b_{s,m} + b_{s,m}^\dagger)$, $L = \sum_{i=1}^N \sigma_i^-$ is the collective lowering operator, $\mathcal{D}[L]\rho = L\rho L^\dagger - \tfrac{1}{2}\{L^\dagger L, \rho\}$, $\gamma^{-1} \in \{5, 50, 500\}\ \mathrm{ps}$, and each dot couples to an independent $4\ \mathrm{K}$ GaAs phonon bath.
We track the collective emission intensity $I(t) = -\frac{d}{dt}\sum_{i=1}^N \langle \sigma_i^+\sigma_i^-\rangle$ and normalize its peak $I^*$ by the exact phonon-free Dicke peak $I_D$.
Full spectral-density parameters and convergence audits appear in Appendix~\ref{app:qd}.

For $N=12$ and $1/\gamma=50\ \mathrm{ps}$, we compare emission over the first $28\ \mathrm{ps}$ using the loss of total excitation in each $0.5\ \mathrm{ps}$ bin.
The reference is the official C++ CCTEMPO calculation at $\Delta t=0.025\ \mathrm{ps}$ and $\varepsilon=10^{-8}$.
The published settings give a similar peak but differ from this reference by $1.45\%$ of $I_D$ at $24.75\ \mathrm{ps}$, whereas tightening that $0.01\ \mathrm{ps}$ run to $\varepsilon = 10^{-9}$ terminates at $11.8\ \mathrm{ps}$ (Appendix~\ref{app:qd}, Fig.~\ref{fig:qd_convergence} and Table~\ref{tab:qd_ref_audit}).

At a $1\%$ error ceiling, the cheapest sampled Bargmann comb with TNBT costs $0.90\ \mathrm{TFLOPs}$ for $0.67\%$ error, compared with $332\ \mathrm{TFLOPs}$ for $0.93\%$ with official C++ CCTEMPO [Fig.~\ref{fig:qd_pareto}(a)].
Both costs cover the original $44.5\ \mathrm{ps}$ propagation.
The SVD comb remains above $1\%$ through $7.52\ \mathrm{TFLOPs}$.

Figure~\ref{fig:qd_pareto}(b) shows how the peak ratio $I^*/I_D$ varies with emitter number.
Prior CCTEMPO calculations stopped at $N=20$, limited by the $128\ \mathrm{GB}$ working memory of their workstation~\cite{richter_2026_comb}.
The TNBT comb reaches $N=40$ phonon-coupled dots ($2^{40}$ electronic basis states) at all three lifetimes.
At the five shared sizes up to $N=20$, the largest deviations of $I^*/I_D$ from the published points are $0.00051$ and $0.0021$ for the $5$ and $500\ \mathrm{ps}$ lifetimes.
For $50\ \mathrm{ps}$, the independent C++ peaks at $N=4$ and $12$ are $0.9460$ and $0.89534$. Our size sweep gives $0.9461$ and $0.8965$, respectively.
The high-rank $N=12$ comb gives $0.89542$ on the common bin grid (Table~\ref{tab:qd_ref_audit}).
Beyond $N = 20$, both $1/\gamma = 50$ and $500\ \mathrm{ps}$ remain on a flat non-Markovian suppression plateau near $I^*/I_D \approx 0.89\text{--}0.895$ up to $N = 40$, indistinguishable within our finite-rank convergence bound.
At $1/\gamma = 5\ \mathrm{ps}$, the burst delay $\tau_d \sim \ln N/(N\gamma)$ falls below the $\sim 3\ \mathrm{ps}$ phonon memory time, driving $I^*/I_D$ upward to $0.982$ at $N = 40$.
Without phonons, our solver recovers the exact Dicke limit ($I^*/I_D = 1$) up to $N = 40$.
Independent refinements at $N = 40$ across backbone rank ($b = 36\text{--}80$), arm rank, local degree, and time step bound our peak-ratio uncertainty to $\lesssim 0.1\%$ at $5\ \mathrm{ps}$ and $\lesssim 0.5\%$ at $50\text{--}500\ \mathrm{ps}$, whereas removing TNBT at $b = 48$ errs by $8\%$ (Table~\ref{tab:qd_n40_conv} in Appendix~\ref{app:qd}).

\subsection{Light-Harvesting Complex 2}
\label{sec:lh2}

\begin{figure*}[t]
    \centering
    \includegraphics[width=\textwidth]{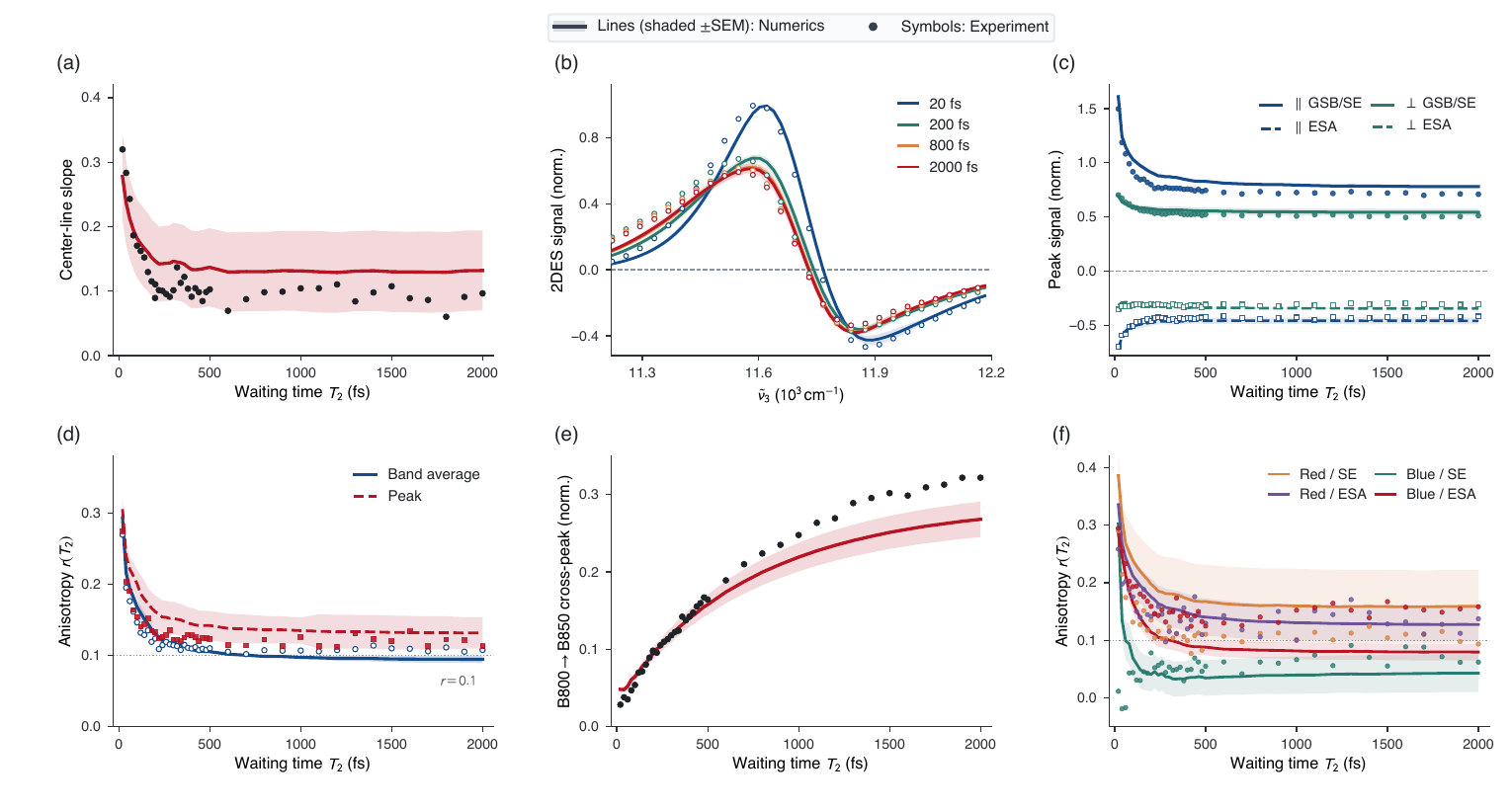}
    \caption{Waiting-time dynamics of LH2 at $293\ \mathrm{K}$ comparing TNBT (lines, shaded $\pm 1$ standard error of the mean, SEM) with experiment~\cite{keil_2026_ultrafast} (symbols). (a)~B850 center-line slope (detection-peak ridge slope vs.\ $\tilde{\nu}_1$) on $12$ disorder configurations with exact six-frame isotropic averaging; panels~(b)--(f) use all $48$ configurations ($108$ trajectories). (b)~B850 $\tilde{\nu}_3$ slices at $\tilde{\nu}_1 = 11.66 \times 10^3\ \mathrm{cm}^{-1}$ for $T_2 = 20, 200, 800, 2000\ \mathrm{fs}$. (c)~Parallel ($\parallel$) and perpendicular ($\perp$) ground-state bleach / stimulated emission (GSB/SE) and excited-state absorption (ESA) peak amplitudes. (d)~B850 polarization anisotropy $r(T_2) = (S_\parallel - S_\perp)/(S_\parallel + 2S_\perp)$ over the $\ge 50\%$ band mask and at the peak, relaxing toward the 2D-ring limit $r = 0.1$. (e)~B800$\to$B850 cross-peak growth. (f)~Anisotropy across red/blue SE and ESA regions.}
    \label{fig:lh2_dynamics}
\end{figure*}

Room-temperature two-dimensional electronic spectroscopy (2DES) of the bacterial light-harvesting complex~2 (LH2) directly resolves intraring delocalization, spectral diffusion, depolarization, and inter-ring energy transfer~\cite{keil_2026_ultrafast}.
Simulating this third-order nonlinear response non-perturbatively from a microscopic Hamiltonian has remained an open problem.
The \textit{Rhodopseudomonas acidophila} LH2 complex contains $27$ bacteriochlorophyll-$a$ pigments arranged in an $18$-pigment B850 ring and a $9$-pigment B800 ring~\cite{papiz_2003_structure}.
Third-order spectroscopy couples the electronic ground state to all $27$ single-exciton states and all $351$ two-exciton states across six rephasing and non-rephasing pathways ($R_1\text{--}R_6$) over three time intervals $(t_1, T_2, t_3)$.
At ambient temperature ($293\ \mathrm{K}$), strong structured vibrational baths, polarization averaging, and static disorder push direct non-perturbative simulations beyond previous exact solvers.
Here we apply TNBT directly to the published $300\ \mathrm{K}$ microscopic Frenkel Hamiltonian, transition dipoles, static disorder, and structured room-temperature spectral densities of Cupellini~\emph{et~al.}~\cite{cupellini_2020_absorption} without fitting any parameters to 2DES data.
Each pigment couples to $88$ or $96$ explicit thermal-Bargmann bath modes ($2{,}520$ active modes in total across the $27$ sites, local degree $D = 6$).
We set the frequency origin of all 2DES maps from the B850 linear absorption peak, dress the third-order response with the measured broadband laser pulse spectrum, and convolve the maps with the experimental spectral resolutions (Appendix~\ref{app:lh2}).

Figures~\ref{fig:lh2_2des} and~\ref{fig:lh2_dynamics} compare TNBT predictions directly against room-temperature measurements over $T_2 = 20\text{--}2000\ \mathrm{fs}$~\cite{keil_2026_ultrafast}.
Aligning the full absorption spectrum at B850 exposes two discrepancies [Fig.~\ref{fig:lh2_2des}(c)].
The model predicts a band separation of $946\ \mathrm{cm}^{-1}$ compared with the measured $814\ \mathrm{cm}^{-1}$ and a B800/B850 peak-height ratio of $1.12$ compared with $0.78$.
After independent alignment of the bands~\cite{cupellini_2020_absorption}, the sampled widths at half maximum are $395$ versus $394\ \mathrm{cm}^{-1}$ for B850 and $297$ versus $312\ \mathrm{cm}^{-1}$ for B800 [Fig.~\ref{fig:lh2_2des}(d,e)].
The correlations of $0.997$ quantify these local lineshapes only.
The stronger relative B800 amplitude is also visible in linear absorption; both the intensity ratio and peak separation depend on the microscopic description of the two rings, as the published Frenkel model uses lipid-membrane parameters and omits charge-transfer mixing~\cite{cupellini_2020_absorption}.
Across all four 2DES waiting times [Fig.~\ref{fig:lh2_2des}(a),(b)], full-map Pearson correlations reach $0.97, 0.95, 0.95,$ and $0.93$ ($0.97\text{--}0.99$ inside the B850 band).
The simulations capture the initial diagonal elongation and sub-$200\ \mathrm{fs}$ rounding of the B850 bleach, the blue-shifted two-exciton ESA, and the decay of B800 accompanied by B800$\to$B850 cross-peak growth.
Figure~\ref{fig:lh2_dynamics} tests six quantitative observables simultaneously: B850 center-line slope decay ($0.28 \to 0.13$ vs.\ experimental $0.32 \to 0.10$, within ensemble SEM), B850 vertical probe slices, parallel and perpendicular GSB/SE and ESA amplitudes, B850 anisotropy relaxing to the 2D-ring limit ($r(2\ \mathrm{ps}) = 0.095$ vs.\ $0.108$), B800$\to$B850 cross-peak rise time ($\tau = 0.72 \pm 0.02\ \mathrm{ps}$ vs.\ $0.90\ \mathrm{ps}$; Appendix~\ref{app:lh2}), and regional anisotropies across red/blue SE and ESA coordinates, reproducing $\text{Blue/SE} < 0.1$ while inverting $\text{Blue/ESA}$ and $\text{Red/SE}$ [Fig.~\ref{fig:lh2_dynamics}(f)].

Because no exact third-order reference exists at $27$ sites, we qualify numerical accuracy through multi-axis convergence, TNBT ablation, and physical invariants (Appendix~\ref{app:lh2}).
At our $27$-site production setting (arm rank $a = 10$, backbone rank $b = 26$, $D = 6$, $\Delta t = 2\ \mathrm{fs}$), refining local degree ($D = 6 \to 10$) shifts the magic-angle 2DES map by $0.42\%$ (GSB/ESA $\le 0.11\%$), halving the time step ($\Delta t = 2 \to 1\ \mathrm{fs}$) shifts the $2\ \mathrm{ps}$ all-parallel signal by $0.3\%$, and stepping from $(a,b) = (8,26)$ or $(10,22)$ to $(10,26)$ shifts the map by $1.4\%$ (Table~\ref{tab:lh2_conv}).
By contrast, removing TNBT leaves an $18.3\%$ magic-angle error at $a = 8$ and $7.4\%$ even at $a = 14$ ($30.2\%$ and $12.9\%$ in cross-polarization).
Across all $108$ production trajectories, worst-case trace error is $2.5 \times 10^{-12}$, the isotropic relation $|3\,\mathrm{MA} - \mathrm{AP} - 2\,\mathrm{CP}|$ among magic-angle ($\mathrm{MA}$), all-parallel ($\mathrm{AP}$, $\parallel$), and cross-polarized ($\mathrm{CP}$, $\perp$) responses holds below $2 \times 10^{-15}$, and bath correlations match the continuum within $0.38\%$ over $2.2\ \mathrm{ps}$.

\begin{acknowledgments}
We thank Mingru Yang for helpful discussions.
Computational resources were provided by the high-performance computing platform at The Hong Kong University of Science and Technology (Guangzhou).
This work was partially supported by the National Natural Science Foundation of China under grant nos. 12404568.
\end{acknowledgments}

\section*{Data Availability}
The code and standardized FMO and quantum-dot benchmark tasks (Appendix~\ref{app:benchmark}) are publicly available at \url{https://github.com/fliingelephant/TNBT}, and the numerical simulation outputs and benchmark reference data are archived on Zenodo at \url{https://doi.org/10.5281/zenodo.25513008}.

\FloatBarrier
\clearpage
\appendix
\section{Extensions to Wavefunction Networks and Variational Dynamics}
\label{app:extensions}

The main text formulates TNBT in linear open-system representations (density operators, HEOM, and path integrals), where system observables are linear functionals of the state and the observability Gramian $Q$ [Eq.~\eqref{eq:gramian}] is exact and state-independent.
Here we show how the same future-observability principle extends in principle to pure-state or purification tensor networks with quadratic readouts and to variational time-evolution methods.

\subsection{Wavefunction and Purification Tensor Networks}

Consider a pure system-plus-bath state or thermal purification $\ket{\Psi(t)}$ evolving unitarily under the composite Hamiltonian $H$ ($\hbar = 1$) as $\ket{\Psi_{k+\tau}} = U_\tau\ket{\Psi_k}$ ($U_\tau = e^{-iH\tau}$).
For a Hermitian system observable $O$, the expectation value $\langle O \rangle_{k+\tau} = \bra{\Psi_k} U_\tau^\dagger \tilde{O} U_\tau \ket{\Psi_k}$ with $\tilde{O} = O \otimes I_B$ is quadratic in $\ket{\Psi_k}$.
For quantum states, this quadratic readout admits two balanced-truncation routes: Kronecker lifting to the density operator $\rho = \ket{\Psi}\bra{\Psi}$ (which recovers the linear formulation in Sec.~\ref{sec:universal_bt}), or staying directly in state space via the quadratic-output observability Gramian of control theory~\cite{benner_2022_gramians}.

To derive the state-space metric directly, perturb $\ket{\Psi_k} \mapsto \ket{\Psi_k} + \ket{\delta\Psi}$:
\begin{equation}
  \delta\langle O \rangle_{k+\tau}
  = 2\operatorname{Re}\braket{z_\tau(O)}{\delta\Psi} + \mathcal{O}(\|\delta\Psi\|^2),
  \label{eq:app_pure_pert}
\end{equation}
where the backward adjoint vector
\begin{equation}
  \ket{z_\tau(O)} = U_\tau^\dagger (O \otimes I_B) U_\tau \ket{\Psi_k}
  \label{eq:app_pure_adjoint}
\end{equation}
is obtained by propagating forward to $t_{k+\tau}$, applying $O \otimes I_B$, and evolving backward under $U_\tau^\dagger$.
Summing the squared first-order observable shifts over lags $\tau \in \mathcal{T}$ and target (or isotropic random) observables $\{O_j\}$ yields
\begin{align}
  \mathcal{E}^{(1)}(\delta\Psi)
  &= \sum_{\tau\in\mathcal{T}} w_\tau \sum_j
     \bigl(2\operatorname{Re}\braket{z_\tau(O_j)}{\delta\Psi}\bigr)^2 \nonumber \\
  &\le 4\bra{\delta\Psi} Q_{\mathrm{pure}} \ket{\delta\Psi},
  \label{eq:app_pure_err}
\end{align}
with Hermitian positive-semidefinite Gramian
\begin{align}
  Q_{\mathrm{pure}}
  &= \sum_{\tau\in\mathcal{T}} w_\tau \sum_j \ket{z_\tau(O_j)}\bra{z_\tau(O_j)} \nonumber \\
  &= \sum_{\tau\in\mathcal{T}} w_\tau \sum_j U_\tau^\dagger \tilde{O}_j P_\tau \tilde{O}_j U_\tau,
  \label{eq:app_pure_gramian}
\end{align}
where $\tilde{O}_j = O_j \otimes I_B$ and $P_\tau = \ket{\Psi_{k+\tau}}\bra{\Psi_{k+\tau}}$ is the forward state covariance at lag $\tau$.
Equation~\eqref{eq:app_pure_gramian} is the single-trajectory counterpart of the quadratic-output observability Gramian~\cite{benner_2022_gramians}.
In particular, setting $O = I_S$ yields $\ket{z_\tau(I_S)} = U_\tau^\dagger U_\tau \ket{\Psi_k} = \ket{\Psi_k}$ for all $\tau$, so the diverging-weight limit recovers first-order norm conservation ($\operatorname{Re}\braket{\Psi_k}{\delta\Psi} = 0$), mirroring trace pinning in Sec.~\ref{sec:universal_bt}.
The same cut-level variational objective [Eq.~\eqref{eq:variational_cut}] and one-sided local weighted SVD [Eq.~\eqref{eq:weighted_svd}] apply directly with $Q_{\mathrm{pure}}$; the main distinction from density-operator TNBT is that $Q_{\mathrm{pure}}$ is first-order and trajectory-dependent.

\subsection{Variational Time Evolution}

Consider a smoothly parameterized variational state $\rho_\theta$ (or wavefunction $\ket{\psi_\theta}$) with parameters $\theta \in \mathbb{R}^p$ and tangent vectors $\kket{v_a} = \partial_{\theta_a}\kket{\rho_\theta}$.
Standard time-dependent variational principle (TDVP) and stochastic reconfiguration (SR) project the exact generator $\mathcal{L}\rho_\theta$ onto the tangent space by minimizing the instantaneous unweighted 2-norm error $\|\sum_a \dot\theta_a \kket{v_a} - \kket{\mathcal{L}\rho_\theta}\|_2^2$, yielding $S\dot\theta = f$ with Gram matrix $S_{ab} = \bbraket{v_a}{v_b}$ and force $f_a = \bbraket{v_a}{\mathcal{L}\rho_\theta}$ (or the Fubini--Study metric for normalized wavefunctions).

Replacing the unweighted norm with the future-observability metric $Q = \sum_i w_i \kket{Z_i}\bbra{Z_i}$ (or $Q_{\mathrm{pure}}$ for pure states) minimizes
\begin{equation}
  \min_{\dot\theta}
  \left\| Q^{1/2}\!\left(\sum_a \dot\theta_a \kket{v_a} - \kket{\mathcal{L}\rho_\theta}\right) \right\|_2^2,
  \label{eq:app_sr_obj}
\end{equation}
giving the observability-weighted tangent-space equations
\begin{equation}
  \begin{aligned}
    S^{(Q)}\dot\theta &= f^{(Q)}, \\
    S^{(Q)}_{ab} &= \bbra{v_a}\,Q\,\kket{v_b}, \qquad
    f^{(Q)}_a = \bbra{v_a}\,Q\,\kket{\mathcal{L}\rho_\theta}.
  \end{aligned}
  \label{eq:app_sr_eq}
\end{equation}
Writing the Jacobian of the projected backward snapshots as $J_{ia} = \bbraket{Z_i}{v_a}$, the metric factorizes as $S^{(Q)}_{ab} = \sum_i w_i J_{ia}^* J_{ib}$, taking the form of a Gauss--Newton (generalized Fisher) metric in future-observable space rather than bare state space.
In 1D and tree tensor networks, the snapshots $\{Z_i\}$ compress linearly into $W$ and the overlaps $\bbraket{Z_i}{v_a}$ are exact.
In Monte Carlo variational solvers, constructing accurate backward trajectories $\{Z_i\}$ and estimating the overlaps $\bbraket{Z_i}{v_a}$ with controlled variance remain open algorithmic directions.

\section{Cumulative vs. Terminal-Time Observability}
\label{app:cumulative}

The observability Gramian in Eq.~\eqref{eq:gramian} sums backward-evolved operators $Z_\tau(O) = (T^\dagger)^\tau(O \otimes I_B)$ over multiple lags $\tau \in \mathcal{T}$.
A natural question arises when only a single observable $O$ at the final time $t_f$ is of interest: since a truncation error $\delta\rho_k$ at step $k$ shifts the final expectation value linearly by $\bbraket{Z_{t_f - t_k}}{\delta\rho_k}$, why sum over intermediate times instead of weighting truncation solely by the terminal-time backward operator $Z_{t_f - t_k}$?
Under exact backward evolution, $Z_{t_f - t_k}$ is indeed the exact local sensitivity---though if one could propagate $Z$ accurately backward to $t = 0$, contracting $\bbraket{Z_{t_f}}{\rho(0)}$ would already yield $\langle O(t_f)\rangle$ directly without running forward evolution.
In practice, the backward guide is itself computed with an approximate, low-rank solver, which changes the behavior qualitatively.

Over long horizons, any approximate low-rank backward pass accumulates truncation errors; under general non-unitary dynamics or bath tracing, $T^\dagger$ additionally contracts operators toward stationary or slowly decaying modes (such as the identity $I_S \otimes I_B$).
Low-rank truncation in the backward pass then erases the small dynamical tail of $Z_{t_f - t_k}$, so a terminal-time metric misses directions that still feed into future system observables.
Summing snapshots over shorter and intermediate times $\tau \in \mathcal{T}$ captures those dynamical directions before long-time backward errors or mode collapse dominate, preserving the relevant observable subspace even when individual long-time backward snapshots are inaccurate.

\begin{figure*}[t]
    \centering
    \includegraphics[width=0.92\textwidth]{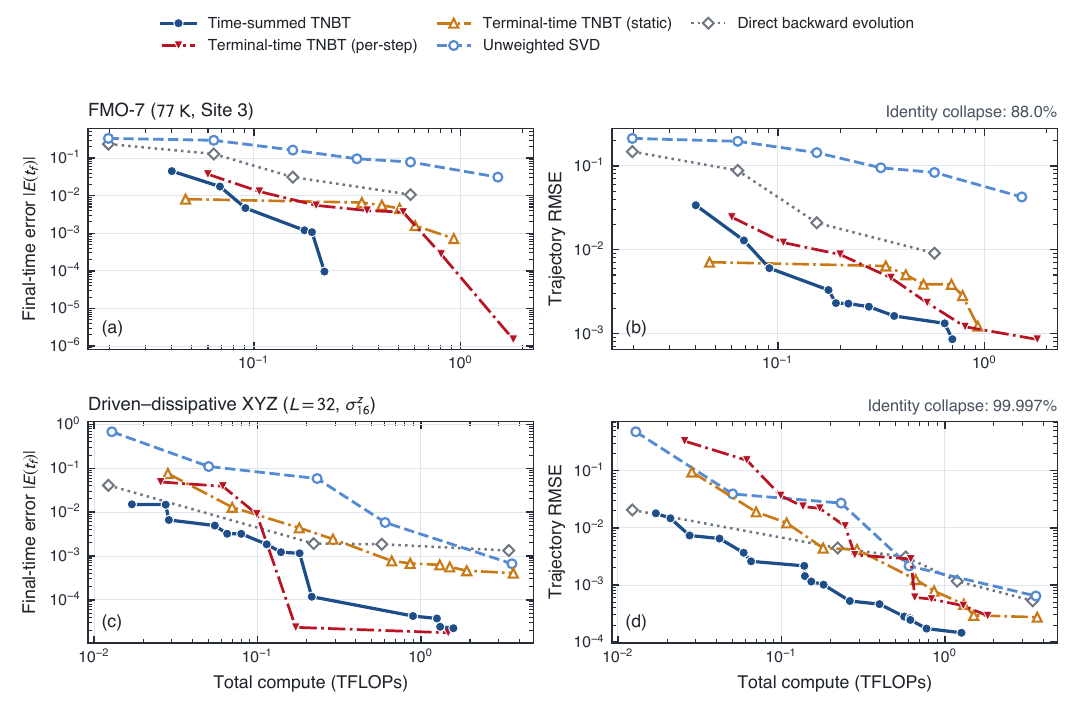}
    \caption{Matched-compute Pareto comparison of time-summed TNBT against static and per-step terminal-time TNBT, unweighted SVD, and direct backward evolution on two open quantum systems: (a),(b)~seven-site FMO at $77\ \mathrm{K}$ ($t_f = 1\ \mathrm{ps}$, Site-3 population, operator comb) and (c),(d)~the $L = 32$-site driven--dissipative $1\mathrm{D}$ XYZ spin chain (target observable $\sigma_{16}^z$~\cite{jin_2016_cluster}). Left panels show final-time error $|E(t_f)| = |\langle O(t_f)\rangle - \langle O_{\mathrm{ref}}(t_f)\rangle|$ and right panels show full-trajectory root-mean-square error (RMSE) versus total compute ($\mathrm{TFLOPs}$, including backward guide construction); all methods use exact trace pinning. Each curve is the lower Pareto frontier over forward and backward bond dimensions (and window length for time-summed TNBT). Percentages above the right panels report the squared Hilbert--Schmidt identity-component fraction of the backward-evolved target operator at $t_f$.}
    \label{fig:cumulative_vs_terminal}
\end{figure*}

Figure~\ref{fig:cumulative_vs_terminal} tests this distinction at matched total compute on two representative open quantum benchmarks, all with exact trace pinning:
(i)~seven-site FMO at $77\ \mathrm{K}$ over $t_f = 1\ \mathrm{ps}$ (Site-3 population, operator comb; $88.0\%$ identity collapse of the low-rank backward operator at $t_f$), and
(ii)~an open-boundary $L = 32$-site driven--dissipative $1\mathrm{D}$ XYZ spin chain evolving under $H = \sum_{j=1}^{L-1}\sum_{\alpha\in\{x,y,z\}} J_\alpha \sigma_j^\alpha\sigma_{j+1}^\alpha$ and local dissipation $\gamma\sum_{j=1}^L \mathcal{D}[\sigma_j^-]$ ($J_x = 0.9, J_y = 1.3, J_z = 1.0, \gamma = 1.0$, target $\sigma_{16}^z$~\cite{jin_2016_cluster}; $99.997\%$ collapse).
We compare time-summed TNBT against static terminal-time TNBT (guiding with the approximate low-rank backward operator $\widetilde{Z}_{t_f}$), per-step terminal-time TNBT (guiding step $k$ with $\widetilde{Z}_{t_f - t_k}$), unweighted SVD, and direct backward evaluation $\bbraket{\widetilde{Z}_t}{\rho(0)}$.

In both models, time-summed TNBT outperforms static and per-step terminal-time guidance by roughly an order of magnitude at low-to-moderate compute (and beats unweighted SVD by up to three orders of magnitude on FMO-7 and more than an order of magnitude on XYZ), while maintaining consistently lower full-trajectory RMSE across the entire compute range.
Per-step terminal-time guidance catches up on final-time error only at high compute, where the backward pass itself approaches exactness.

\section{Local Oscillator Bases and Implementation Details}
\label{app:details}

In the comb-network instantiation (Sec.~\ref{sec:instantiation}), each bath mode is a damped harmonic oscillator with frequency $\omega$, damping rate $\gamma$, and temperature $T$, coupled linearly to a system site via $g\hat{n}_s(b + b^\dagger) = \sqrt{2}\,g\hat{n}_s\hat{q}$, where $\hat{q} = (b + b^\dagger)/\sqrt{2}$ and $\hat{p} = -i(b - b^\dagger)/\sqrt{2}$.
Its free dynamics follow the thermal Lindblad generator
\begin{equation}
  \mathcal{L}_0\rho = -i\omega[b^\dagger b, \rho] + \gamma(\bar{n} + 1)\mathcal{D}[b]\rho + \gamma\bar{n}\mathcal{D}[b^\dagger]\rho,
  \label{eq:app_lindblad}
\end{equation}
with $\mathcal{D}[L]\rho = L\rho L^\dagger - \tfrac{1}{2}\{L^\dagger L, \rho\}$, mean thermal occupation $\bar{n} = (e^{\hbar\omega / k_B T} - 1)^{-1}$, and thermal phase-space width $\sigma = \sqrt{2\bar{n} + 1}$.
Introducing dimensionless thermal coordinates $(u, v) = (\sqrt{2}\,q/\sigma,\, \sqrt{2}\,p/\sigma)$, the stationary thermal state has Wigner function
\begin{equation}
  W_{\mathrm{th}}(q, p) = \frac{1}{\pi\sigma^2}\,e^{-(u^2 + v^2)/2}.
  \label{eq:app_wth}
\end{equation}
We consider three finite-dimensional operator bases for each oscillator mode.

\subsection{Thermal Bargmann Polynomial Basis}

The mode Wigner function is expanded as a polynomial perturbation around the thermal equilibrium Gaussian:
\begin{align}
  W(q, p) &= \sum_{m+n \le D} c_{m,n}\,\phi_{m,n}(q, p), \nonumber \\
  \phi_{m,n}(q, p) &= \frac{\operatorname{He}_m(u)\operatorname{He}_n(v)}{\sqrt{m!\,n!}}\,W_{\mathrm{th}}(q, p),
  \label{eq:app_bargmann_wigner}
\end{align}
where $\operatorname{He}_m$ is the probabilists' Hermite polynomial of degree $m$, giving local dimension $d = (D+1)(D+2)/2$.
In characteristic-function space, $\chi(\xi_q, \xi_p) = \iint e^{i(\xi_q q + \xi_p p)} W(q, p)\,dq\,dp$ with thermal Gaussian $\chi_{\mathrm{th}}(\xi_q, \xi_p) = e^{-\sigma^2(\xi_q^2 + \xi_p^2)/4}$, this expansion takes the Bargmann monomial form
\begin{align}
  \frac{\chi(\xi_q, \xi_p)}{\chi_{\mathrm{th}}(\xi_q, \xi_p)} &= \sum_{m+n \le D} c_{m,n}\,\frac{z_1^m z_2^n}{\sqrt{m!\,n!}}, \nonumber \\
  z_1 &= \frac{i\sigma}{\sqrt{2}}\xi_q, \qquad
  z_2 = \frac{i\sigma}{\sqrt{2}}\xi_p.
  \label{eq:app_bargmann_chi}
\end{align}
The basis is orthonormal under the thermal-weighted $L^2$ inner product
\begin{equation}
  \langle W_1, W_2\rangle_{\mathrm{th}} = \iint \frac{W_1^*\,W_2}{W_{\mathrm{th}}}\,dq\,dp = \sum_{m,n} c_{m,n}^{(1)*}\,c_{m,n}^{(2)}.
  \label{eq:app_bargmann_ip}
\end{equation}
Because the expansion is centered on $W_{\mathrm{th}}$, both the initial thermal state ($\phi_{0,0} = W_{\mathrm{th}}$) and the bath trace ($\iint \phi_{m,n}\,dq\,dp = \delta_{m0}\delta_{n0}$) sit at index $(0,0)$.
The free damped evolution preserves total degree $m + n$, and linear Gaussian steps project analytically onto degree $\le D$.

\subsection{Hilbert--Schmidt Wigner--Hermite Basis}

To match the physical Hilbert--Schmidt inner product in phase space, the Wigner function is expanded in orthonormal Hermite--Gaussian functions scaled by $\sigma$:
\begin{align}
  W(q, p) &= \frac{1}{\sqrt{\pi}\,\sigma^2} \sum_{m+n \le D} c_{m,n}\,\psi_m(u)\psi_n(v), \nonumber \\
  \psi_m(u) &= \frac{H_m(u)\,e^{-u^2/2}}{\sqrt{2^m m!\sqrt{\pi}}},
  \label{eq:app_wh}
\end{align}
where $H_m$ is the physicists' Hermite polynomial and $D$ is even, again with $d = (D+1)(D+2)/2$.
Since $\operatorname{Tr}(\rho_1^\dagger\rho_2) = 2\pi\iint W_1^* W_2\,dq\,dp$, the $\ell^2$ inner product of coefficients equals the Hilbert--Schmidt inner product up to $\sigma^{-2}$:
\begin{equation}
  \operatorname{Tr}(\rho_1^\dagger\rho_2) = \frac{1}{\sigma^2}\sum_{m,n} c_{m,n}^{(1)*}\,c_{m,n}^{(2)}.
  \label{eq:app_wh_ip}
\end{equation}
The thermal state still occupies index $(0,0)$ since $\psi_0(u)\psi_0(v) = \sqrt{\pi}\,\sigma^2 W_{\mathrm{th}}(q, p)$.
The bath trace is a linear functional $\operatorname{Tr}\rho = \sum_{m,n} t_m^{(1)} t_n^{(1)} c_{m,n}$ with $t_0^{(1)} = 1$, $t_{2k}^{(1)} = \sqrt{(2k-1)/(2k)}\,t_{2k-2}^{(1)}$, and $t_{2k+1}^{(1)} = 0$.

\subsection{Orthonormal Hermitian Fock Basis}

Alternatively, the mode Hilbert space is truncated to the lowest $n_b$ number states $\{|0\rangle, \dots, |n_b - 1\rangle\}$, and the density operator is expanded as $\rho = \sum_{\alpha=0}^{n_b^2 - 1} c_\alpha E_\alpha$ in a real orthonormal Hermitian basis satisfying $\operatorname{Tr}(E_\alpha E_\beta) = \delta_{\alpha\beta}$ ($d = n_b^2$).
Specifically, $E_0 = I/\sqrt{n_b}$, followed by $n_b - 1$ traceless diagonal operators and $n_b(n_b - 1)$ off-diagonal symmetric and antisymmetric pairs $(|j\rangle\langle k| + |k\rangle\langle j|)/\sqrt{2}$ and $-i(|j\rangle\langle k| - |k\rangle\langle j|)/\sqrt{2}$ ($j < k$).
Here $\|c\|_2 = \|\rho\|_F$ is the exact Hilbert--Schmidt norm, the trace selects index $0$ ($\operatorname{Tr}\rho = \sqrt{n_b}\,c_0$), and the thermal initial state $\rho_{\mathrm{th}} \propto \sum_{n=0}^{n_b - 1}[\bar{n}/(\bar{n} + 1)]^n |n\rangle\langle n|$ populates all diagonal basis elements.

\subsection{Comparison}

The three bases trade off local norm structure and cutoff behavior.
The thermal Bargmann basis adapts naturally to arbitrary temperature $T$ with minimal local degree $D$ and places both the thermal state and the trace at index $0$, using a thermal-weighted norm.
The Wigner--Hermite and Fock bases are Hilbert--Schmidt orthonormal, imposing phase-space degree ($D$) and photon-number ($n_b$) cutoffs, respectively.
Under TNBT, the observability Gramian $Q$ reweights modes by their future influence on $\rho_S(t)$ regardless of the local base norm, while convergence in the local cutoff ($D$ or $n_b$) is verified separately.

\subsection{Trace Pinning, Krylov Updates, and Factor Extraction}

\paragraph{Conserved trace functionals.}
On any bipartition cut with local matrix $M$ and right-side physical trace covector $\tau_{\mathrm{tr}}$, pinning $\tau_{\mathrm{tr}}$ losslessly retains the image $M\tau_{\mathrm{tr}}$ (or fixes $\tau_{\mathrm{tr}}$ directly in the new basis to transport the functional across sweeps) and reserves the remaining rank $r$ for weighted truncation of the traceless residual $M_\perp$ [Eq.~\eqref{eq:weighted_svd}].
In a hard-core ket-bra excitation-number population sector $(n,n)$, the restricted trace equals the electronic identity tensored with the physical bath trace pulled back onto each oscillator arm.
Each reachable diagonal bond charge $(n_{\mathrm{blk}}, n_{\mathrm{blk}})$ carries a unique partial identity: on a block of $j$ sites containing $n_{\mathrm{blk}}$ excitations, its empty and occupied parent blocks enter with amplitudes $\sqrt{(j - n_{\mathrm{blk}})/j}$ and $\sqrt{n_{\mathrm{blk}}/j}$, respectively.
Both sweep orientations retain this direction, including during bond expansion, while the adjoint backbone retains the stationary physical identity in dual coordinates.
For each local site or bond tensor vector $x$ and Hermitian commutator generator $K_c$ on sweep site or bond $c$, the Krylov time step starts from $K_c x$ and evaluates $x - i h\,\varphi_1(-i h K_c) K_c x$ with $\varphi_1(z) = (e^z - 1)/z$ for signed substep $h$, keeping the increment strictly in the range of $K_c$ and preserving the trace to machine precision.
Optical coherence sectors are evaluated through dipole pairings rather than trace functionals.

\paragraph{Metric factor extraction.}
Let $X$ stack the weighted backward snapshot amplitudes across a cut with the retained-side index on the left, so $Q_A = X X^\dagger$.
When the target bond rank $r$ is small enough to reduce arithmetic, we compute a randomized range finder by orthogonalizing $X\Omega$ for a Gaussian test matrix $\Omega$, pulling its left basis back through $X^\dagger$, and orthogonalizing to obtain a right trial basis $Y$; otherwise we work in the full local space.
From the thin SVD $XY = U\Sigma V^\dagger$ with leading rank-$r$ factors $(U_r, \Sigma_r, V_r)$, the retained basis $Y V_r$ carries measurement factor $\Sigma_r$ (since $X Y V_r = U_r \Sigma_r$).
On a lossless cut retaining the original coordinates, a rectangular square-root factor $Q_A^{1/2}$ ($Q_A^{1/2\dagger}Q_A^{1/2} = Q_A$) follows directly from a thin QR factorization of $X^\dagger$, preserving measurement weights without ever inverting $Q_A$.

\section{Models and Simulation Details}
\label{app:models}

\subsection{Fenna--Matthews--Olson Complex}
\label{app:fmo}

\paragraph{Model and initial state.}
We use the seven-site FMO Hamiltonian and site transition dipoles (Tables~S1 and~S2 of Ref.~\cite{lorenzoni_2025_full})~\cite{lorenzoni_2025_full,adolphs_2006_proteins}.
Each site couples linearly to an identical bath of $31$ damped harmonic oscillators ($217$ modes in total) fitted to the structured FMO spectral density at $T = 77\ \mathrm{K}$~\cite{somoza_2019_dissipation,lorenzoni_2025_full}.
The system is initialized in the pure laser-excited state $\rho(0) = \ket{\psi_0}\bra{\psi_0}$ with amplitudes $\psi_{0,s} \propto \bm{\mu}_s \cdot \mathbf{e}$ for polarization $\mathbf{e} = (0.25, 0.85, 0)$, normalized to $\operatorname{Tr}\rho(0) = 1$, and evolved to $t = 1000\ \mathrm{fs}$.
Errors are scored as $\max_{t \in \mathcal{G}} \|\rho(t) - \rho_{\mathrm{ref}}(t)\|_\infty$ on the common $8\ \mathrm{fs}$ grid $\mathcal{G} = \{0, 8, \dots, 1000\}\ \mathrm{fs}$ against the deposited DAMPF reference trajectory ($\chi = 35$, $\Delta t = 0.5\ \mathrm{fs}$, local Fock cutoff $n_b = 10$ on the four strongest modes and $n_b = 4$ on the remaining modes)~\cite{lorenzoni_2025_full}.

\paragraph{Solvers, sweeps, and FLOP accounting.}
All computational costs report total floating-point operations (offline guide construction plus online time evolution), measured via XLA/JAX cost analysis for JAX solvers and exact dense-contraction/SVD counts for official C++ ACE and DAMPF:
\begin{itemize}
    \item \emph{DAMPF}: JAX-ported DAMPF at $\Delta t = 1\ \mathrm{fs}$ swept over $\chi \in \{4, 6, 8, 10, 12, 16, 20\}$, plus the deposited $\chi = 27$ ($\Delta t = 1\ \mathrm{fs}$) point~\cite{lorenzoni_2025_full}.
    \item \emph{Official C++ CCTEMPO}: unmodified upstream \texttt{CCTEMPO} binary from the ACE package~\cite{cygorek_2022_simulation,cygorek_2024_sublinear,richter_2026_comb} swept over $\Delta t \in \{1, 4, 8\}\ \mathrm{fs}$ and relative singular-value thresholds $\varepsilon \in \{10^{-3}, 3\times 10^{-4}, 10^{-4}, 3\times 10^{-5}, 10^{-5}\}$.
    \item \emph{Bargmann operator comb}: thermal-Bargmann polynomial basis with local cutoff $D = 6$ (Appendix~\ref{app:details}), swept over $\Delta t \in \{4, 8\}\ \mathrm{fs}$ and arm bond dimension $r \in \{4, 6, 8, 10, 12, 16, 20, 28\}$, comparing standard canonical SVD (in the thermal-weighted $L^2$ inner product) against TNBT. A single forward sweep outputs $\rho(t)$ at every intermediate time step.
    \item \emph{JAX single-excitation CCTEMPO}: our independent JAX implementation of single-excitation CCTEMPO~\cite{richter_2026_comb} using fixed-bond-dimension truncation ($r \in \{4, 6, 8, 10, 12, 14, 16, 20, 24\}$) across $\Delta t \in \{1, 2, 4, 8\}\ \mathrm{fs}$, comparing standard canonical SVD (in the Hilbert--Schmidt inner product) against TNBT with an offline adjoint guide (approximately $0.0053\ \mathrm{TFLOPs}$ at $8\ \mathrm{fs}$ and $0.102\ \mathrm{TFLOPs}$ at $1\ \mathrm{fs}$).
\end{itemize}

\begin{table}[t]
\centering
\footnotesize
\setlength{\tabcolsep}{2.8pt}
\caption{Selected operating points for FMO-7 ($T = 77\ \mathrm{K}$, $1\ \mathrm{ps}$, $\Delta t$ in fs), scored against the published DAMPF reference ($\chi = 35$, $\Delta t = 0.5\ \mathrm{fs}$). Costs include offline guide construction and online propagation.}
\label{tab:fmo_bench}
\begin{tabular}{@{}lcccc@{}}
\toprule
Solver & $\Delta t$ & Rank / $\varepsilon$ & TFLOPs & Error \\
\midrule
DAMPF & $1$ & $\chi = 12$ & $1.89 \times 10^{3}$ & $9.4 \times 10^{-3}$ \\
C++ CCTEMPO & $1$ & $\varepsilon = 10^{-5}$ & $2.19 \times 10^{2}$ & $1.55 \times 10^{-2}$ \\
Comb (SVD) & $8$ & $r = 20$ & $2.50$ & $1.89 \times 10^{-2}$ \\
Comb (TNBT) & $8$ & $r = 8$ & $0.21$ & $9.0 \times 10^{-3}$ \\
Comb (TNBT) & $8$ & $r = 20$ & $2.79$ & $5.0 \times 10^{-3}$ \\
CCTEMPO (SVD) & $8$ & $r = 16$ & $1.15$ & $9.6 \times 10^{-3}$ \\
CCTEMPO (TNBT) & $1$ & $r = 12$ & $10.78$ & $7.93\times10^{-3}$ \\
CCTEMPO (TNBT) & $8$ & $r = 12$ & $0.460$ & $7.22\times10^{-3}$ \\
CCTEMPO (TNBT) & $8$ & $r = 4$ & $0.021$ & $1.45 \times 10^{-2}$ \\
CCTEMPO (TNBT) & $8$ & $r = 6$ & $0.054$ & $8.0 \times 10^{-3}$ \\
CCTEMPO (TNBT) & $4$ & $r = 24$ & $12.4$ & $5.0 \times 10^{-3}$ \\
\bottomrule
\end{tabular}
\end{table}

\paragraph{Reference uncertainty floor.}
Independent high-rank cross-checks establish that the published DAMPF ($\chi = 35$, $n_b = 10/4$) reference carries a finite-truncation uncertainty of $\approx 5 \times 10^{-3}$ ($0.5\%$): a self-converged CCTEMPO trajectory ($\Delta t = 2\ \mathrm{fs}$, $r = 40$; trace error $5.3 \times 10^{-12}$) agrees with $r = 32$ to $7.7 \times 10^{-4}$, with $\Delta t = 1\ \mathrm{fs}, r = 32$ to $1.3 \times 10^{-3}$, and with a high-cutoff Bargmann comb ($D = 8$, $r = 40$, $0\text{--}520\ \mathrm{fs}$) to $2.0 \times 10^{-3}$, while differing uniformly from the $\chi = 35$ DAMPF trajectory by $4.9 \times 10^{-3}$.
Consequently, converged solvers in Fig.~\ref{fig:fmo}(a) saturate at the $\approx 5 \times 10^{-3}$ reference band.

\subsection{Quantum-Dot Superradiance}
\label{app:qd}

\begin{figure}[!b]
    \centering
    \includegraphics[width=\columnwidth]{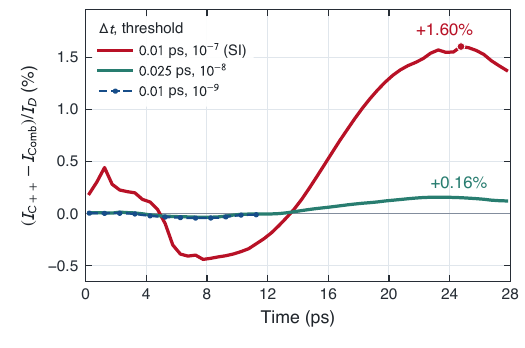}
    \caption{Convergence of the C++ CCTEMPO waveform $I_{\mathrm{C++}}$ for $12$ dots at $4\ \mathrm{K}$ and $1/\gamma=50\ \mathrm{ps}$. We subtract the high-rank Bargmann comb intensity $I_{\mathrm{Comb}}$ ($b=36$, $\Delta t=0.1\ \mathrm{ps}$) in each $0.5\ \mathrm{ps}$ bin and normalize by the Dicke peak $I_D$. Red shows the settings in the Supplementary Material of Ref.~\cite{richter_2026_comb} (labeled SI in the legend). Green shows the reference for Fig.~\ref{fig:qd_pareto}(a). The dashed curve ends at the last complete bin, $11.5\ \mathrm{ps}$.}
    \label{fig:qd_convergence}
\end{figure}

\paragraph{Model and bath discretization.}
Each of the $N$ identical quantum dots couples via $n_s = \sigma_s^+\sigma_s^-$ to an independent super-Ohmic GaAs acoustic-phonon bath at $T = 4\ \mathrm{K}$~\cite{krummheuer_2005_pure,richter_2026_comb}:
\begin{equation}
  J(\omega) = \frac{\omega^3}{4\pi^2\rho_m\hbar c_s^5}
  \left[D_e e^{-\omega^2 a_e^2 / (4 c_s^2)} - D_h e^{-\omega^2 a_h^2 / (4 c_s^2)}\right]^2,
\end{equation}
with electron and hole confinement radii $a_e = 4\ \mathrm{nm}$ and $a_h = a_e / 1.15$, mass density $\rho_m = 5370\ \mathrm{kg\,m^{-3}}$, longitudinal sound speed $c_s = 5110\ \mathrm{m\,s^{-1}}$, deformation potentials $D_e = +7\ \mathrm{eV}$ and $D_h = -3.5\ \mathrm{eV}$, and frequency cutoff $\omega_{\max} = 10\ \mathrm{rad\,ps^{-1}}$.
In the operator comb, the continuum bath is discretized onto an undamped midpoint frequency grid chosen so the recurrence time exceeds the simulation horizon ($84$ modes per site for $N = 12$, $t_{\max} = 44.5\ \mathrm{ps}$), represented in the thermal-Bargmann polynomial basis ($D = 4$).
\paragraph{Accuracy and cost for twelve dots.}
For Fig.~\ref{fig:qd_pareto}(a), the Bargmann comb uses an unscaled Pauli basis, arm rank $8$, backbone ranks $8,12,16,24,36$ and steps of $0.1,0.25,0.5\ \mathrm{ps}$.
The official C++ code~\cite{richter_2026_comb} uses $0.05\ \mathrm{ps}$ steps, a $25.6\ \mathrm{ps}$ memory and thresholds from $10^{-3}$ to $10^{-7}$.
The original runs costed in this panel extend to $44.5\ \mathrm{ps}$ ($44.55\ \mathrm{ps}$ for ACE).
The archived C++ cost sweep uses twelve times the tagged-dot population, exploiting exchange symmetry.
The convergence study and the reference use the sum over all twelve dots. In a separate $28\ \mathrm{ps}$ C++ run, summing all sites gives $0.83\%$ error at $\varepsilon=10^{-6}$.

\paragraph{Independent check of the C++ waveform.}
We compute $\bar I_j=[N_{\mathrm{ex}}(t_j)-N_{\mathrm{ex}}(t_{j+1})]/(0.5\ \mathrm{ps})$ from the total excitation $N_{\mathrm{ex}}(t) = \sum_{i=1}^N \langle \sigma_i^+\sigma_i^-\rangle$ on consecutive half-ps bins.
All errors use complete bins. We retain the raw populations, so trace loss remains visible.
At the parameters in the Supplementary Material of Ref.~\cite{richter_2026_comb}, the reproduced peak is $0.89176 I_D$ (published point $0.89189 I_D$).
Figure~\ref{fig:qd_convergence} shows that the discrepancy from the high-rank comb changes sign after the peak and reaches $+1.60\%$ of $I_D$ at $24.75\ \mathrm{ps}$.
The discrepancy from the new C++ reference at that time is $+1.45\%$.
Thus the published threshold does not resolve this waveform at the $1\%$ level for $N=12$.

At the same $0.01\ \mathrm{ps}$ step, the two runs at $\varepsilon=10^{-9}$ give peak ratios $0.89527$ and $0.89528$.
Both reach the burst maximum but end before $12\ \mathrm{ps}$.
At $0.025\ \mathrm{ps}$ and $10^{-8}$, the independent C++ trajectory reaches $28\ \mathrm{ps}$.
It agrees with the $0.05\ \mathrm{ps}$, $3\times10^{-8}$ run within $0.052\%$ of $I_D$ through $27\ \mathrm{ps}$.
The largest difference between the $28\ \mathrm{ps}$ reference and the high-rank comb is $0.157\%$.
We use this discrepancy to indicate the scale on which rankings can depend on the reference.

\begin{table}[t]
\centering
\footnotesize
\setlength{\tabcolsep}{3.1pt}
\caption{Official C++ CCTEMPO at $4\ \mathrm{K}$ and $1/\gamma=50\ \mathrm{ps}$. Times are in ps. The last two columns give the maximum deviation as a percentage of $I_D$ from the high-rank comb ($b=36$, $0.1\ \mathrm{ps}$, peak $0.89542 I_D$) before and after the $10.5\ \mathrm{ps}$ bin edge. We compare up to the last complete bin, capped at $28\ \mathrm{ps}$. A separate trace diagnostic at the published setting reached $12.99\ \mathrm{ps}$ with drift $3.8\times10^{-3}$.}
\label{tab:qd_ref_audit}
\begin{tabular}{@{}lccccc@{}}
\toprule
$(\Delta t,\varepsilon)$ & End & Trace drift & $I^*/I_D$ & Early & Late \\
\midrule
\multicolumn{6}{@{}l}{Twelve dots} \\
$(0.01,10^{-7})$ & $44.5$ & --- & $0.89176$ & $0.441$ & $1.603$ \\
$(0.01,10^{-8})$ & $17.2$ & $1.1\times10^{-3}$ & $0.89122$ & $0.420$ & $0.502$ \\
$(0.01,10^{-9})$ & $11.83$ & $3.6\times10^{-5}$ & $0.89527$ & $0.044$ & $0.013$ \\
$(0.025,10^{-8})$ & $28.0$ & $2.5\times10^{-4}$ & $0.89534$ & $0.036$ & $0.157$ \\
$(0.05,3\times10^{-8})$ & $27.3$ & $1.4\times10^{-4}$ & $0.89578$ & $0.035$ & $0.143$ \\
\midrule
\multicolumn{6}{@{}l}{Four dots (comb peak $0.9461I_D$)} \\
$(0.05,10^{-8})$ & $25.0$ & $<10^{-5}$ & $0.9460$ & --- & --- \\
\bottomrule
\end{tabular}
\end{table}

\paragraph{Peak intensity versus emitter number.}
For the size sweep in Fig.~\ref{fig:qd_pareto}(b), we multiply each Pauli coefficient of weight $w$ by $g^w$ with $g=1/\sqrt{N}$ and undo this scaling at readout.
We use centered differences at the native integration step for the interior comb peaks in that figure.
The $N=12$ C++ star uses the same $0.5\ \mathrm{ps}$ bins as the waveform test.
The numerical peak checks in Table~\ref{tab:qd_ref_audit} use the higher-resolution comb calculation in Fig.~\ref{fig:qd_convergence}.

\paragraph{Convergence verification at $N = 40$.}
To verify accuracy beyond the $N = 20$ CCTEMPO ceiling, Table~\ref{tab:qd_n40_conv} summarizes independent refinements at $N = 40$ across backbone rank $b$, arm rank $a$, Bargmann degree $D$, and time step $\Delta t$.
At $1/\gamma = 5\ \mathrm{ps}$, $b = 48 \to 64$ and $\Delta t / 2$ agree within $0.1\%$.
At $1/\gamma = 50$ and $500\ \mathrm{ps}$, refining $b = 36 \to 48 \to 64 \to 80$ along with $a = 12$, $D = 6$, and $\Delta t / 2$ bounds the remaining finite-rank uncertainty to $\lesssim 0.5\%$ (at $b = 80$ for $50\ \mathrm{ps}$, $I^*/I_D = 0.8944$, matching $500\ \mathrm{ps}$ at $0.8949$ within $0.05\%$).
By contrast, removing TNBT (trace-pinned SVD at $b = 48$) drops $I^*/I_D$ to $0.8102$ ($8\%$ error).

\begin{table}[t]
\centering
\footnotesize
\setlength{\tabcolsep}{3.5pt}
\caption{Five-axis convergence check of Comb (TNBT) at $N = 40$ ($2^{40}$ Hilbert space, $T = 4\ \mathrm{K}$, $1/\gamma$ in ps; $g = 1$ denotes the unscaled Pauli basis).}
\label{tab:qd_n40_conv}
\begin{tabular}{@{}lccc@{}}
\toprule
Configuration ($N = 40$) & $1/\gamma$ & $I^*/I_D$ & Trace err. \\
\midrule
TNBT, $b = 36$ & $50$ & $0.8887$ & $8.6 \times 10^{-11}$ \\
TNBT, $b = 48$ & $50$ & $0.8892$ & $1.6 \times 10^{-10}$ \\
TNBT, $b = 48, a = 12$ & $50$ & $0.8900$ & $8.7 \times 10^{-11}$ \\
TNBT, $b = 48, D = 6$ & $50$ & $0.8891$ & $1.8 \times 10^{-10}$ \\
TNBT, $b = 48, \Delta t / 2$ & $50$ & $0.8903$ & $4.7 \times 10^{-11}$ \\
TNBT, $b = 64$ & $50$ & $0.8908$ & $7.1 \times 10^{-11}$ \\
TNBT, $b = 80$ ($g = 1$) & $50$ & $0.8944$ & $2.5 \times 10^{-5}$ \\
SVD (trace-pin), $b = 48$ & $50$ & $0.8102$ & $2.2 \times 10^{-5}$ \\
\midrule
TNBT, $b = 48 \to 64$ & $5$ & $0.9819 \to 0.9821$ & $\le 1.1 \times 10^{-12}$ \\
TNBT, $b = 48 \to 64$ & $500$ & $0.8932 \to 0.8949$ & $\le 1.2 \times 10^{-10}$ \\
\bottomrule
\end{tabular}
\end{table}

\subsection{Light-Harvesting Complex 2}
\label{app:lh2}

\paragraph{Microscopic model and experimental reduction.}
We adopt the published $300\ \mathrm{K}$ lipid-membrane molecular-dynamics Frenkel Hamiltonian, site transition dipoles, Gaussian static disorder ($\sigma_{\mathrm{B850}} = 270\ \mathrm{cm}^{-1}$, $\sigma_{\mathrm{B800}} = 40\ \mathrm{cm}^{-1}$), and three pigment-class spectral densities (B850$\alpha$, B850$\beta$, B800) of Cupellini~\emph{et~al.}~\cite{cupellini_2020_absorption}, evaluated with thermal occupations at the $293\ \mathrm{K}$ experimental temperature of Keil~\emph{et~al.}~\cite{keil_2026_ultrafast}.
The electronic state space comprises the ground state, all $27$ single-exciton states, and all $351$ two-exciton pairs (zero biexciton shift).
Each pigment couples to a compact thermal-Bargmann bath ($D = 6$) packing $88$, $96$, and $96$ modes for B850$\alpha$, B850$\beta$, and B800 ($2{,}520$ active modes across the $27$ sites from a nominal $27 \times 96 = 2{,}592$ budget), reproducing the continuum complex bath correlation functions $C(t)$ within $0.38\%, 0.30\%,$ and $0.23\%$ (root-mean-square, RMS, $\le 0.11\%$) over $0\text{--}2200\ \mathrm{fs}$ and detailed balance within $2.9 \times 10^{-15}$.
For linear absorption we subtract the experimental baseline $0.124$, the mean over $9524\text{--}9990\ \mathrm{cm}^{-1}$.
In Fig.~\ref{fig:lh2_2des}(c) we shift the entire numerical spectrum by $-210.1\ \mathrm{cm}^{-1}$ and normalize each spectrum at B850.
For the separate lineshape comparisons in panels (d,e), we use the measured peak of each band for normalization and shift the calculated B850 and B800 bands by $-210.1$ and $-342.7\ \mathrm{cm}^{-1}$, respectively.
Widths denote the span of detector samples at or above half maximum.
For 2DES, all six third-order pathways ($R_1\text{--}R_6$) are evaluated over $t_1, t_3 \in [0, 240]\ \mathrm{fs}$ ($\Delta t = 2\ \mathrm{fs}$, saved every $8\ \mathrm{fs}$) and $T_2 \in [0, 2200]\ \mathrm{fs}$ (providing a $200\ \mathrm{fs}$ guard band past $T_2 = 2000\ \mathrm{fs}$ so finite-pulse endpoint error stays below $0.31\%$) using backward $t_3$ detection combs, dressed by the measured broadband NOPA pulse spectrum and convolved with the experimental Gaussian spectral resolutions ($\mathrm{FWHM} = 33$ and $55\ \mathrm{cm}^{-1}$, corresponding to $\sigma_{\mathrm{res}} = 14.0$ and $23.4\ \mathrm{cm}^{-1}$ along $\tilde{\nu}_1$ and $\tilde{\nu}_3$), registered to the B850 band origin, and normalized to the $T_2 = 20\ \mathrm{fs}$ magic-angle maximum. Both simulated and experimental B800$\to$B850 cross-peak rise times $\tau$ ($0.72 \pm 0.02\ \mathrm{ps}$ vs.\ $0.90\ \mathrm{ps}$) are obtained by fitting $A - B e^{-T_2/\tau}$ over $T_2 \in [100, 2000]\ \mathrm{fs}$ on the integrated magic-angle cross-peak.

\paragraph{Disorder ensemble, convergence, and invariants.}
Production simulations use arm rank $a = 10$, backbone rank $b = 26$, $D = 6$, $\Delta t = 2\ \mathrm{fs}$, and one alternating adjoint iteration.
The ensemble comprises $48$ disorder configurations organized into $24$ antithetic pairs across four blocks ($108$ trajectories total): Block~0 ($12$ configurations) evaluates all six exact icosahedral isotropic orientation frames, while Blocks~1--3 ($36$ configurations) evaluate one rotated frame each with equal $1/48$ disorder weights and grouped jackknife SEM bands.
Because single-frame sampling exhibits a $3.8\times$ fourth-order B850 amplitude swing between in-plane and out-of-plane axes, the nonlinear center-line slope in Fig.~\ref{fig:lh2_dynamics}(a) is reported on the exact six-frame isotropic 12-configuration ensemble, while Figs.~\ref{fig:lh2_2des}(b) and~\ref{fig:lh2_dynamics}(b)--(f) use the full 48-configuration ($108$-trajectory) ensemble.
Table~\ref{tab:lh2_conv} summarizes the independent two-site exact third-order check, multi-axis convergence, no-TNBT ablation, and physical invariants across all $108$ trajectories.

\begin{table}[t]
\centering
\footnotesize
\setlength{\tabcolsep}{3pt}
\caption{LH2 293 K 2DES numerical qualification across magic-angle ($\mathrm{MA}$), all-parallel ($\mathrm{AP}$), and cross-polarized ($\mathrm{CP}$) maps: independent exact two-site check, single-configuration multi-axis convergence and no-TNBT ablation relative to production ($a = 10, b = 26, D = 6, \Delta t = 2\ \mathrm{fs}$), and worst-case invariants across all $108$ production trajectories.}
\label{tab:lh2_conv}
\begin{tabular}{@{}lc@{}}
\toprule
Qualification check & Value \\
\midrule
Exact 2-site 2DES ($6$ path.\ $\times$ $3$ pol.) & $\le 6 \times 10^{-4}$ \\
Degree $D = 6 \to 10$ (MA/AP/CP) & $0.42/0.54/0.87\%$ \\
Arm $a = 8 \to 10$ at $b = 26$ (MA/AP/CP) & $1.41/1.65/1.74\%$ \\
Backbone $b = 22 \to 26$ (MA/AP/CP) & $1.42/1.31/2.63\%$ \\
Step $\Delta t = 2 \to 1\ \mathrm{fs}$ ($2\ \mathrm{ps}$ AP) & $0.3\%$ \\
Guide $500 \to 2000\ \mathrm{fs}$ ($2\ \mathrm{ps}$, MA/CP) & $1.17/1.51\%$ \\
No-TNBT SVD, $a = 8$ (MA/CP) & $18.26/30.16\%$ \\
No-TNBT SVD, $a = 14$ (MA/CP) & $7.37/12.91\%$ \\
\midrule
Bath $C(t)$ ($0\text{--}2.2\ \mathrm{ps}$), max/RMS & $\le 0.38 / 0.11\%$ \\
Worst trace error ($108$ traj.) & $2.5 \times 10^{-12}$ \\
Worst $|3\,\mathrm{MA} - \mathrm{AP} - 2\,\mathrm{CP}|$ & $< 1.8 \times 10^{-15}$ \\
Worst $\|\rho_S - \rho_S^\dagger\|_F$ / $\min\mathrm{eig}$ & $(7.0 / {-1.4})\times 10^{-3}$ \\
\bottomrule
\end{tabular}
\end{table}

\section{Open-Quantum-Dynamics Benchmark}
\label{app:benchmark}

\begin{table*}[t]
\centering
\caption{Summary of the released FMO and quantum-dot ($4\ \mathrm{K}$, $1/\gamma = 50\ \mathrm{ps}$) benchmark instances. Primary cases use a $1\%$ worst-case accuracy threshold within a $50\ \mathrm{TFLOPs}$ budget, with $2\%$ and $5\%$ diagnostic tiers also reported. Independent checks give the maximum deviation of each frozen reference from a second solver, finer time step, higher rank, or rescaled local basis on common output times.}
\label{tab:benchmark}
\begin{tabular*}{\textwidth}{@{\extracolsep{\fill}}llll}
\toprule
Case & Target output (window, grid) & Frozen reference & Independent check \\
\midrule
FMO, $77\ \mathrm{K}$ & $7$ site populations ($0$--$1000\ \mathrm{fs}$, $1\ \mathrm{fs}$) & CCTEMPO ($1\ \mathrm{fs}$, $r = 32$) & $0.09\%$ ($2\ \mathrm{fs}$, $r = 40$); $0.16\%$ (comb) \\
FMO, $300\ \mathrm{K}$$^{\dagger}$ & $7$ site populations ($0$--$1000\ \mathrm{fs}$, $1\ \mathrm{fs}$) & Bargmann comb ($4\ \mathrm{fs}$, $r = 24$) & $0.13\%$ (CCTEMPO); $0.15\%$ ($1\ \mathrm{fs}$) \\
QD, $N = 4$ & Binned $I(t)$ ($0$--$28\ \mathrm{ps}$, $0.5\ \mathrm{ps}$) & Bargmann comb ($b = 24$) & $0.20\%$ ($b = 16$) \\
QD, $N = 8$ & Binned $I(t)$ ($0$--$28\ \mathrm{ps}$, $0.5\ \mathrm{ps}$) & Bargmann comb ($b = 24$) & $0.04\%$ ($0.5\ \mathrm{ps}$); $0.13\%$ (basis) \\
QD, $N = 12$ & Binned $I(t)$ ($0$--$28\ \mathrm{ps}$, $0.5\ \mathrm{ps}$) & C++ ACE ($0.025\ \mathrm{ps}$, $\varepsilon = 10^{-8}$) & $0.16\%$ (comb, $b = 36$) \\
\midrule
QD, $N = 16$--$40$$^{*}$ & Binned $I(t)$ ($15$--$30\ \mathrm{ps}$, $0.15$--$0.25\ \mathrm{ps}$) & Bargmann comb ($b = 36$--$80$) & $0.28\%$--$1.83\%$ (rank/basis) \\
\bottomrule
\end{tabular*}
\begin{flushleft}
\footnotesize
$^{\dagger}$At $300\ \mathrm{K}$, the converged Bargmann comb ($r = 24$) and CCTEMPO ($r = 20$) agree within $0.13\%$ (site-1 population $0.1245$ at $1\ \mathrm{ps}$), whereas the published DAMPF ($\chi = 28$) trajectory~\cite{lorenzoni_2025_full} differs by $1.09\%$ ($0.1353$).\\
$^{*}$Optional unranked scaling diagnostics ($N \in \{16, 20, 24, 30, 32, 40\}$) with $1\%$ tolerance at $N = 16$, $2\%$ at $N \in \{20, 24, 32, 40\}$, and $5\%$ at $N = 30$ (single trajectory).
\end{flushleft}
\end{table*}

To facilitate direct comparisons across future open-system solvers, we release the seven-site FMO and waveguide quantum-dot problems from Sec.~\ref{sec:results} as a lightweight, self-contained benchmark in the companion repository (including standardized Harbor agent-evaluation task bundles).
Together, the two tasks test finite-temperature non-Markovian memory across $217$ ($77\ \mathrm{K}$) or $231$ ($300\ \mathrm{K}$) structured vibrational modes and an exponentially growing $2^N$ electronic space coupled to $4\ \mathrm{K}$ acoustic phonon baths.

Each instance supplies only the physical Hamiltonian, bath specification, and a $50\ \mathrm{TFLOPs}$ compute cap; solvers choose their own representation, grid, and truncation scheme.
Accuracy requires worst-case entrywise error within $1\%$ of a frozen converged reference (in population units for FMO, or units of the phonon-free Dicke peak $I_D$ for quantum dots).
Incomplete solvers are ranked by the longest accurate time prefix; complete solvers are ranked by total metered FLOPs, including offline setup or guide construction (Table~\ref{tab:benchmark}).

\bibliography{references}

\end{document}